# Voltage tuning, miscibility and mechanical stability of 3d transition-metal-substituted $LiNiPO_4$ cathodes from first principles

Jamal Abou Haibeh[a,b], Félix Therrien[b], Mohamed Houache[c], Yaser Abu-Lebdeh[c], Samuel Huberman[a,d,*]

[a]Department of Chemical Engineering, McGill University, 3610 University Street, Montréal, QC H3A 0C5, Canada
[b]Mila, 6666 Saint-Urbain Street, #200, Montréal, QC H2S 3H1, Canada
[c]National Research Council Canada, 1200 Montreal Road, Ottawa, ON K1A 0R6, Canada
[d]Department of Physics, McGill University, 3600 University Street, Montréal, QC H3A 2T8, Canada

## Abstract

Olivine $LiNiPO_4$ could store about 850 Wh $kg^{-1}$, the highest of the phosphate olivines, because its $Ni^{2+}/Ni^{3+}$ redox couple lies near 5.1 V. This voltage is above the oxidation limit of common carbonate electrolytes, so the Ni capacity cannot be used in practice. Replacing part of the Ni with another transition metal can lower the voltage, but it can also cost capacity, raise the mixing energy or weaken the lattice. In this study, we compare nine 3d substituents (Sc–Zn) in ordered $LiNi_{1-x}M_xPO_4$ cells at substitution fractions $x$ = 0.25–1, using density-functional theory with linear-response Hubbard corrections. For each composition, we compute the average voltage, theoretical specific energy, mixing energy, delithiation strain and elastic stability. Fe gives the best balance. At $x = 0.50$, it lowers the average voltage from 5.10 to 4.42 V and keeps one Li per formula unit. Assuming all the Li is extracted, it stores 744 Wh $kg^{-1}$, 17% more than $LiFePO_4$ computed the same way. Its mixing energy is about half that of Mn or Cr. V lowers the voltage further only if $V^{2+}$ survives synthesis, the Li vacancies that compensate $Sc^{3+}$ and $Ti^{3+}$ cut the capacity, and Cr- and Cu-rich cells are elastically unstable. Screening substituents on voltage, capacity, mixing and elastic stability, rather than on voltage alone, shows which are worth synthesizing.

*Corresponding author
E-mail address: samuel.huberman@mcgill.ca (S. Huberman)

# Nomenclature

| | |
|---|---|
| $A^{\mathrm{U}}$, $E_i$ | Universal anisotropy index and axial Young modulus along axis $i$, Table B.2 |
| $a_i$ | Length of lattice vector $i$ ($i = 1, 2, 3$ for $a$, $b$, $c$), with superscripts lith and del for the lithiated and delithiated cells, Eq. (3) |
| $B$, $G$ | Bulk and shear moduli, with subscripts V, R and H for the Voigt, Reuss and Hill values, Eq. (B.1) |
| $b$, $k$ | Band index and wavevector, Eq. (D.1) |
| $C_{ij}$, $S$ | Elastic stiffness constants in Voigt notation, Eq. (3), and compliance, $C^{-1}$, Table B.2 |
| $E$ | Total energy, per formula unit or per Li atom in Eqs. (1) and (4), with subscripts DFT and DFT+U in Eq. (A.3), and ref in Fig. A.1 |
| $E_{\mathrm{Hub}}$ | Hubbard energy, the second term of Eq. (A.3), Appendix A |
| $E_{\mathrm{g}}$, $E_{\mathrm{VBM}}$ | Band gap, Fig. 7, and valence-band maximum on the electron-energy axis of Fig. G.4 |
| $e$ | Elementary charge, Eq. (1) |
| $e_j$, $\sigma_i$ | Strain and stress components in Voigt notation, Appendix A |
| $F$, $M_{\mathrm{w}}$ | Faraday constant and molar mass per formula unit of the lithiated composition, Eq. (2) |
| $f$ | Fermi–Dirac distribution, Eq. (D.1) |
| $K_{\mathrm{IC}}$ | Fracture toughness from the model of Niu et al., Appendix B and Fig. G.3 |
| M | Substituent on the Ni site (Sc–Zn) |
| $N$, $N_k$ | Count of spin-resolved d-occupation eigenvalues above 0.5, Table E.1, and of $k$-points, Eq. (D.1) |
| $N_{\mathrm{Ni}}$, $n$ | Number of Ni sites and of substituent sites in the cell, Eq. (A.2) |
| $n^{I\sigma}$ | Occupation matrix of site $I$ and spin $\sigma$, Eq. (A.3) |
| $n_I$ | Projected d-orbital occupation of site $I$, Eq. (A.1) |
| P1–P4 | The four Ni sites of the conventional cell, Fig. 2 |
| $Q_{\mathrm{th}}$, $W_{\mathrm{sp}}$ | Theoretical specific capacity and specific energy, Eq. (2) |
| $T$ | Temperature, Eq. (D.1) |
| $T_{\mathrm{c}}$, $k_{\mathrm{B}}$ | Miscibility temperature, $\Omega/2k_{\mathrm{B}}$, and Boltzmann constant, Section 2.4.2 |
| $U$, $U_I$, $J$ | On-site Coulomb parameter, effective value at site $I$, Eq. (A.4), and exchange parameter |
| $U_{\mathrm{eff}}$ | Effective Hubbard parameter, $U - J$, Eq. (A.3) |
| $\bar{U}_{\mathrm{Ni}}$, $\bar{U}_{\mathrm{M}}$ | Site-averaged Hubbard parameters of Ni and of the substituent, Eq. (A.2) |
| $V$ | Cell volume, Table B.1 and Eq. (D.1), and $\Delta V/V$ its change on delithiation, Fig. G.2 |
| $\overline{V}$ | Average intercalation voltage, Eq. (1) |
| $v$, $\varepsilon_{bk}$ | Band velocity and band energy, Eq. (D.1) |
| $x$ | Substituent fraction on the Ni site |
| $y$, $y_{\mathrm{max}}$ | Li content per formula unit, and its value in the lithiated cell, $1 - \delta x$ |
| $y_1$, $y_2$ | Lower and upper Li contents in Eq. (1) |
| $\alpha$, $\beta$ | Cartesian directions, Eq. (D.1) |
| $\delta$ | Charge of the substituent relative to $Ni^{2+}$, 0 for V–Zn and 1 for Sc and Ti, Eq. (4) |
| $\Delta E_{\mathrm{mix}}$ | Mixing energy relative to the end members, equal to the mixing enthalpy at zero pressure, Eq. (4) |
| $\varepsilon_i$, $\sigma_i^{\mathrm{mis}}$ | Axial misfit strain and misfit-stress component, Eq. (3) |
| $\mu$ | Electronic chemical potential, Eq. (D.1) |
| $\sigma$ | Spin index, Eq. (A.3) |
| $\sigma^{\mathrm{mis}}_{\mathrm{vM}}$ | Von Mises equivalent of the misfit stress, Section 2.4.1 |
| $\sigma/\tau$ | Electrical conductivity divided by the relaxation time, Eq. (D.1) |
| $\varphi_J$ | Potential shift applied to site $J$ in the linear-response calculation, Eq. (A.1) |
| $\chi$, $\chi_0$ | Interacting and bare (Kohn–Sham) occupation-response matrices, Eqs. (A.1) and (A.4) |
| $\Omega$ | Regular-solution interaction parameter, Section 2.4.2 |

# 1. Introduction

Olivine phosphates $LiMPO_4$ share one crystal structure, and the transition metal M sets their voltage. The $M^{2+}/M^{3+}$ couple lies near 3.5 V against $Li^+/Li$ in $LiFePO_4$, near 4.1 V in $LiMnPO_4$ and near 4.8 V in $LiCoPO_4$ [1–5]. $LiNiPO_4$ would extend this series to the highest energy. With a theoretical capacity of about 170 mAh $g^{-1}$ [6–8] near 5.1 V [6,7], it could deliver about 850 Wh $kg^{-1}$ for full lithium extraction. That voltage is also its main limitation. Li-ion cells commonly use the salt $LiPF_6$ dissolved in a mixture of ethylene carbonate and diethyl carbonate as the electrolyte. This electrolyte begins to oxidize near 4.5–4.7 V [9], whereas the $Ni^{2+}/Ni^{3+}$ couple of $LiNiPO_4$ lies above 5 V [10]. Charging into the Ni couple therefore oxidizes the electrolyte as well. Okada et al. charged $LiNiPO_4$ to 5.2 V in a carbonate electrolyte and saw no discharge plateau [11]. Wolfenstine and Allen observed oxidation and reduction peaks near 5.3 and 5.1 V in a sulfone electrolyte, only for a carbon-coated sample and without a reported capacity [10]. Carbon-coated $LiNiPO_4$ and $LiNi_{0.8}Co_{0.2}PO_4$ also showed reversible Ni peaks near 5.1–5.3 V in a carbonate electrolyte, whereas carbon-free $LiNiPO_4$ showed none [12]. A review of these results attributes the poor access to the Ni couple to Li/Ni antisite defects and electrolyte oxidation, and notes that even at low C-rates (slow charge and discharge) no $LiNiPO_4$ cathode has kept more than 86% of its capacity over 100 cycles [13]. $LiNiPO_4$ thus offers the most energy on paper but cannot yet deliver it. Lowering its voltage below the electrolyte limit while keeping most of its lithium would make much of that energy usable.

Substituting another metal for part of the Ni is one way to lower the voltage. In mixed olivines, the transition-metal composition shifts the redox potentials [14–16] and changes the discharge capacity and voltage profile [15]. Muraliganth and Manthiram found that the lower-voltage couple rises and the higher-voltage couple falls in mixed Fe–Mn, Fe–Co and Mn–Co olivines [15]. In $Li(Mn_{0.6}Fe_{0.4})PO_4$, for example, more than 160 mAh $g^{-1}$ comes from an Fe plateau near 3.4 V followed by a Mn plateau near 4 V [17]. A substituent can also have drawbacks. A trivalent ion such as $Sc^{3+}$ or $Ti^{3+}$ needs a Li vacancy for charge balance, which removes capacity. In lithiated Mn–Fe–Ni olivines, the mixing energy grows with the volume mismatch between the single-metal end members, $LiMnPO_4$, $LiFePO_4$ and $LiNiPO_4$ [14], and a large mixing energy favours phase separation. The misfit between the lithiated and delithiated phases also depends on the transition metal, about 10.8% in volume for $LiMnPO_4$ against 6.5–6.9% for $LiFePO_4$, and a smaller misfit eases strain accommodation during cycling [18]. A useful substituent must lower the voltage without a large penalty on any of these counts.

Experiments on substituted $LiNiPO_4$ support this idea but do not compare the substituents under the same conditions. Olivine $LiNi_{1-x}Co_xPO_4$ [19,20] and $LiNi_{1-x}Fe_xPO_4$ [21] have been prepared without a detected second olivine phase across $0 \leq x \leq 1$. In $LiNi_{1-x}Co_xPO_4$, all the discharge capacity came from the Co plateau, even after charging to 5.8–6.0 V in a sulfone electrolyte [3]. In $LiNi_{0.6}Fe_{0.4}PO_4$, charging to 4.3 V reached only the Fe couple, although chemical oxidation removed nearly all the lithium [21]. Fe and Mn have also been added at lower concentrations [22,23]. These studies differ in synthesis route, carbon content and electrolyte, and conductive phosphide networks can dominate the measured conductivity of olivine samples [24,25].

Calculations offer a common basis, but the existing ones are sparse. Snydacker and Wolverton computed mixing energies and the redox shifts of dilute substituents in Mn–Fe–Ni olivines [14], and Malik et al. computed voltage profiles of mixed Fe–Mn olivines [16]. Zhang et al. screened 3d, 4d and 5d substituents at $x = 0.25$ in $LiNiPO_4$ by voltage, volume change, band gap and elastic stability, using a semilocal functional without a Hubbard term and referencing voltages to experimental $LiNiPO_4$ [26]. Most recently, Lama et al. studied transition-metal substitution mainly at $x \approx 0.06$ in $LiFePO_4$, with a Hubbard correction reported only for Fe [27].

Without the Hubbard term, semilocal functionals spread the 3d electrons over too many sites and place the occupied 3d levels too high. This lowers the calculated voltages of the single-metal olivines by 0.5–1.3 V, depending on the metal and the functional [4,28,29]. Shifting all voltages by one experimental reference therefore cannot remove this error for every substituent. The same error shrinks the band gap, which Zhang et al. [26] found to be 0.92 eV for $LiNiPO_4$, against 3.78 eV with a Hubbard term [22]. It also distorts the spin moments and volumes of the delithiated phases [4], the energies of mixed-valence cells [28] and the elastic constants [30].

Here, we compare nine 3d substituents, M = Sc–Zn, in $Li_{1-\delta x}Ni_{1-x}M_xPO_4$ at $x$ = 0.25, 0.50, 0.75 and 1, using ordered configurations of the conventional four-formula-unit olivine cell. Three choices set this study apart from previous work. First, we cover every 3d substituent over this composition range and compute voltage, capacity, mixing energy, delithiation misfit and elastic stability for the same cells. Second, all calculations use density-functional theory with a Hubbard correction (DFT+U), and we compute the Hubbard parameters of Ni and of each substituent from first principles [31–33]. We also test the method on the single-metal olivines, against the measured voltage plateaus of $LiFePO_4$, $LiMnPO_4$ and $LiCoPO_4$ and the cyclic-voltammetry peaks of $LiNiPO_4$. Third, we balance the charge of each substituent. Divalent V–Zn replace $Ni^{2+}$ directly ($\delta = 0$). Sc and Ti, in contrast, are not known as divalent ions in phosphates. Sc-containing phosphates do not react even with Li metal, so Sc stays $Sc^{3+}$. In Ti phosphates, lithium insertion near 2.5 V reduces $Ti^{4+}$ to $Ti^{3+}$, and $Ti^{2+}$ has not been confirmed in these phosphates [25]. We therefore model both as trivalent and compensate each $Sc^{3+}$ or $Ti^{3+}$ with one Li vacancy ($\delta = 1$).

A good cathode candidate must first lower the voltage while keeping capacity. It must then mix into $LiNiPO_4$ at a modest energy cost, keep the delithiation misfit small and leave the lattice elastically stable. We use the electronic structure to explain which ions are oxidized and why the voltage falls.

# 2. Computational methods

Figure 1 summarizes the calculation sequence. We relax the starting structures with the generalized gradient approximation (GGA), compute the Hubbard parameters by linear response and relax the candidate configurations with DFT+U. For each composition we keep the lowest-energy configuration among those tested, relax it again and compute all properties from that structure.

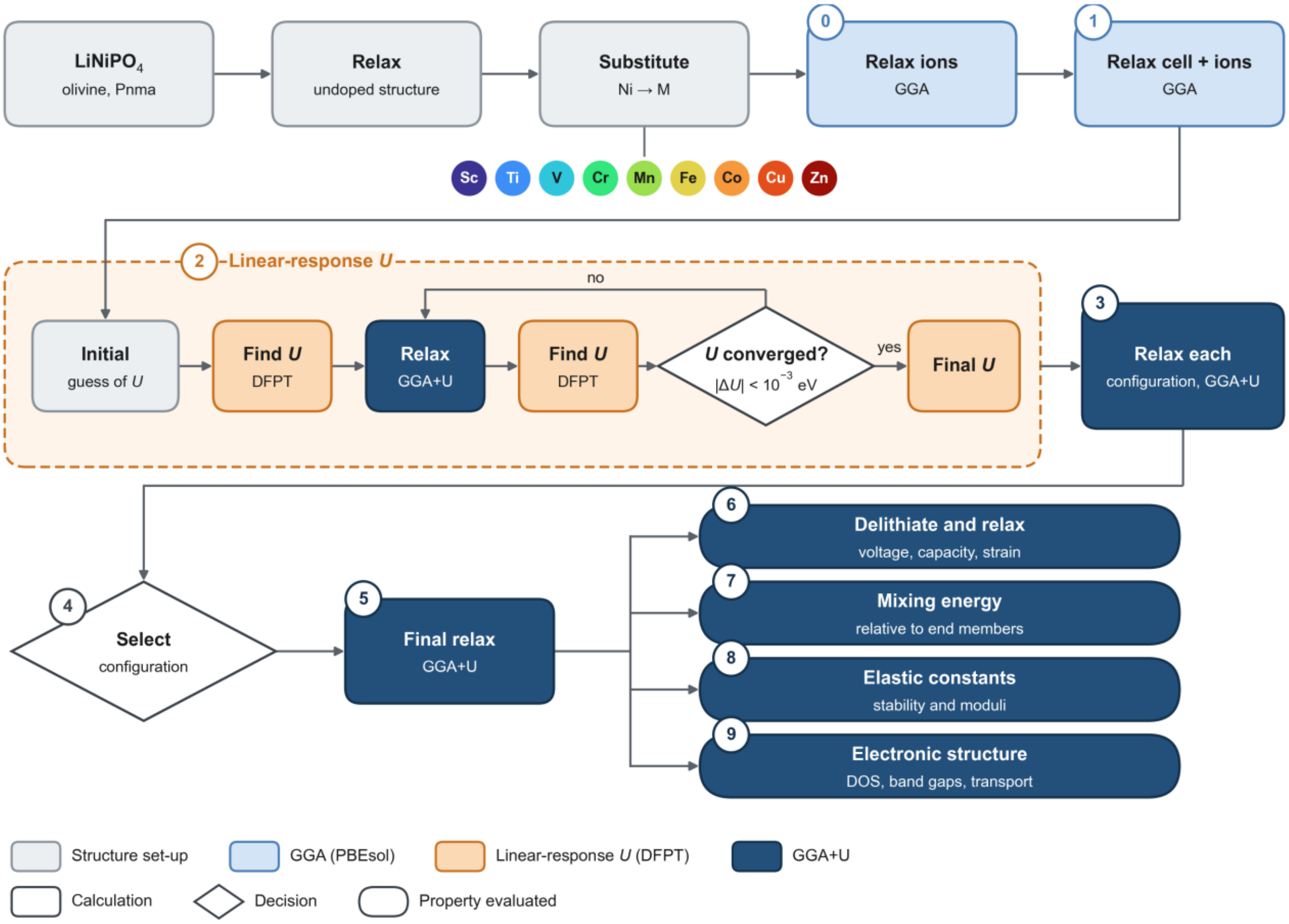

***Fig. 1.*** *Calculation workflow for $LiNiPO_4$ and the substituted cells. Box colour gives the level of theory and box shape the role of each step, as listed in the key. Step 2 repeats the linear-response calculation of U and the GGA+U relaxation until U converges (Section 2.3). In step 4, “Select configuration” keeps the relaxed arrangement with the lowest total energy among those tested at each composition. Steps 6–9 give the properties discussed in Section 3.*

## 2.1.Host structure and calculation settings

We start from orthorhombic olivine $LiNiPO_4$ (Pnma), whose conventional cell contains four formula units (28 atoms) with Li and Ni on octahedral sites and isolated $PO_4$ tetrahedra [6,34–36]. All spin-polarized calculations use pw.x of Quantum ESPRESSO 7.3.1 [37–39] with pseudopotentials from the Standard Solid-State Pseudopotentials (SSSP) library [40]. We use the SSSP PBEsol Precision v2.0 set, generated with the same parameters as the verified set for the Perdew–Burke–Ernzerhof (PBE) functional [41], together with PBEsol, the PBE functional revised for solids [42]. The local density approximation often underestimates lattice constants by about 1% and PBE usually overestimates them by a similar amount, whereas PBEsol reduces both errors [42,43].

We base the charge-density cutoff on the SSSP recommendations and choose a wavefunction cutoff of 90 Ry and a $\Gamma$-centred $3 \times 5 \times 6$ Monkhorst–Pack mesh [44] from our convergence tests (Appendix A). Body-centred-cubic Li metal, the voltage reference, uses the same cutoffs and a $\Gamma$-centred $13 \times 13 \times 13$ Monkhorst–Pack mesh. We use a Gaussian smearing of 0.001 Ry, converge total energies to $10^{-12}$ Ry and relax cell shape, volume and atomic positions with the Broyden–Fletcher–Goldfarb–Shanno (BFGS) algorithm. We initialize magnetic transition-metal ions in high-spin states with the $LiNiPO_4$ antiferromagnetic order known from neutron scattering [45,46]. At $x = 0.50$ and 0.75 we compare it with two other collinear orders and keep the lowest (Appendix C).

## 2.2.Substituted cells and configuration selection

We model substitution by replacing Ni on its crystallographic site (Fig. 2). The conventional cell has four Ni sites, so replacing one, two, three or all four of them gives $x = 0.25$, 0.50, 0.75 or 1. The 36 compositions use ordered configurations of this cell. Chemical disorder and dilute substitution in larger supercells are outside the scope of this screen. The $x = 1$ end members of the V, Cr, Cu and Zn series (olivine $LiVPO_4$, $LiCrPO_4$, $LiCuPO_4$ and $LiZnPO_4$) and of the Sc and Ti series (Li-free $ScPO_4$ and $TiPO_4$) are hypothetical. We compute them to complete each series and as references for the mixing energies (Section 2.4.2). Li/Ni antisite defects, in which Li and Ni swap sites, can block the Li diffusion channels of $LiNiPO_4$. Neutron diffraction found Li on about 3% of the Ni sites at 700 °C and 15% at 900 °C, and the exchange reversed on slow cooling [47]. Our cells contain no antisites and therefore describe slowly cooled samples. Appendix A gives the relaxed space groups.

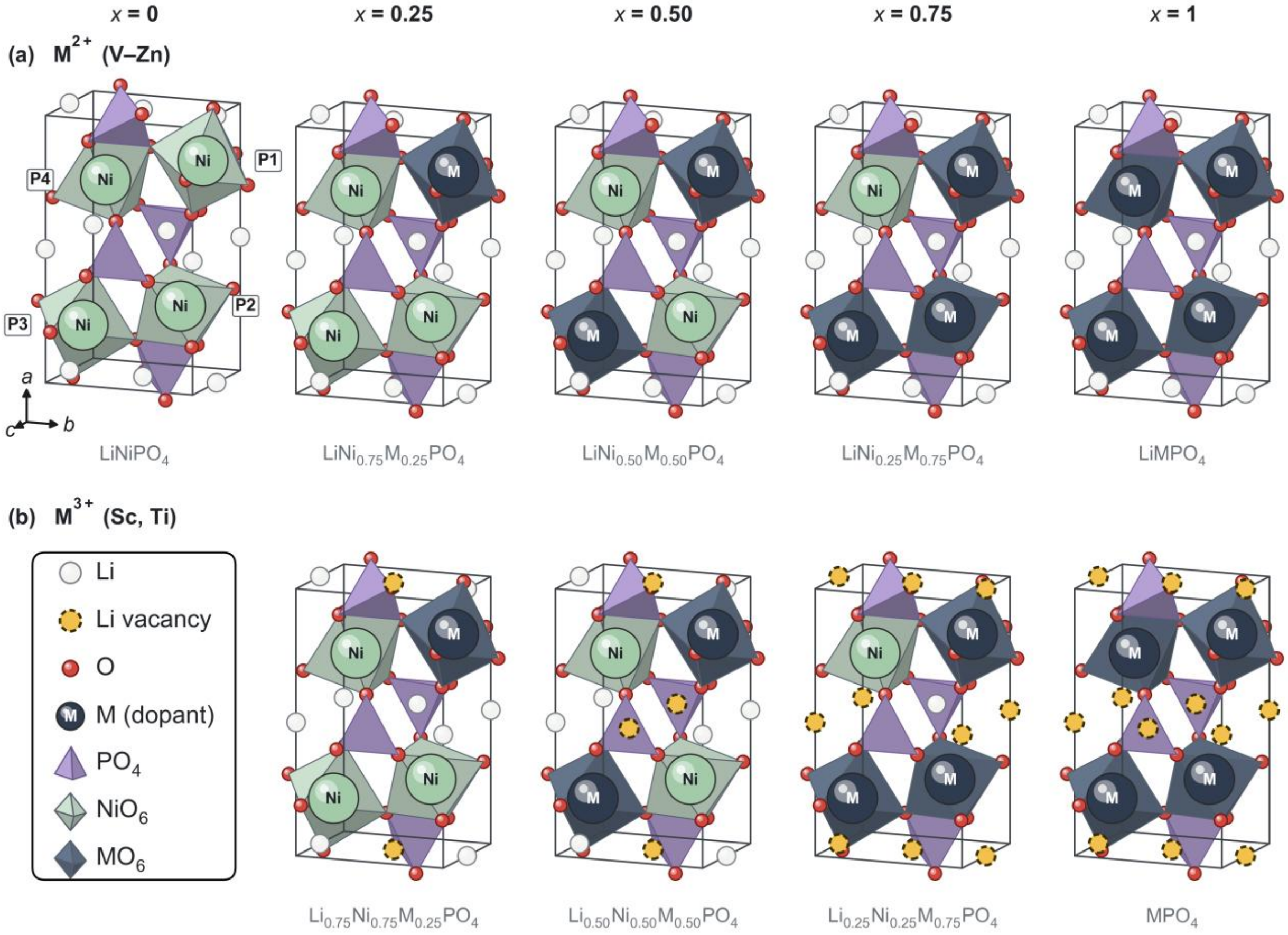

***Fig. 2.*** *Ordered substitution on the Ni sublattice of olivine $LiNiPO_4$. (a) Divalent substituents (M = V–Zn) and (b) trivalent substituents (Sc, Ti) at $x$ = 0, 0.25, 0.50, 0.75 and 1. P1–P4 label the four Ni sites of the conventional cell. We compensate each trivalent substituent with one Li vacancy (dashed circle), so the $x = 1$ cells in (b) are the Li-free $ScPO_4$ and $TiPO_4$ references. The $x = 0.50$ cells show the P1 + P3 pair, selected for Sc, V, Mn, Fe and Cu and equivalent in the host to the P2 + P4 pair selected for Ti and Zn. Cr and Co use P1 + P2.*

Sc and Ti enter as trivalent ions. In stoichiometric test cells without vacancies, the projected occupations show $Sc^{3+}$ or $Ti^{3+}$ next to a reduced $Ni^{+}$ ion (Appendix F). In the production cells we therefore remove one Li per Sc or Ti, which restores $Ni^{2+}$. V, Cr, Mn, Fe, Co, Cu and Zn replace $Ni^{2+}$ as divalent ions. In every lithiated cell used here, the projected occupations and local moments confirm these charge states, with all Ni as $Ni^{2+}$. This gives $Li_{1-\delta x}Ni_{1-x}M_xPO_4$ with $\delta = 1$ for Sc and Ti and $\delta = 0$ otherwise. The starting Li content $y_{max} = 1 - \delta x$ sets the theoretical capacity.

For V and Cr, we use the divalent state, without Li vacancies. $Cr^{3+}$ and $V^{3+}$ have been reported on the Mn site of doped $LiMnPO_4$ [48,49], $V^{3+}$ is common in phosphate frameworks, where $V^{2+}$ appears only on electrochemical reduction near 2 V [25], and attempts to make olivine $LiCr^{II}PO_4$ at 800 °C gave a mixture of other phases, some of them containing $Cr^{3+}$ [50]. Our V and Cr results therefore describe the divalent case, and whether synthesis can retain $V^{2+}$ or $Cr^{2+}$ needs experimental tests.

For each intermediate composition, we compare the symmetry-distinct arrangements of the substituents on the four Ni sites, and for Sc and Ti also the distinct Li-vacancy placements. At $x$ =

0.25, the four sites are equivalent by symmetry, and their computed energies differ only on the microelectronvolt scale per cell, the numerical noise of the calculation. At $x = 0.50$, the two substituents can occupy inequivalent pairs. In step 4 of Fig. 1 we keep the relaxed arrangement with the lowest total energy, computed with the same Hubbard parameters and settings, and use it for all properties unless stated otherwise.

## 2.3.Hubbard parameters

We use the rotationally invariant DFT+U formulation of Dudarev et al. [51], applied to the 3d states of Ni and of the substituent through ortho-atomic projectors [33]. We compute the effective parameters by linear response [31] with density-functional perturbation theory (DFPT) in hp.x [32,52,53], alternating parameter and geometry updates until successive $U$ values differ by less than $10^{-3}$ eV (Fig. 1, step 2). We then hold the species-averaged values fixed within each series, because energies computed with different $U$ are not directly comparable [54]. Cococcioni and Marzari instead recompute the parameters for each composition [28]. Our linear-response Ni parameter changes little with the substituent and stays within 0.08 eV of the host value in every series (Appendix F), and Section 3.1 tests the fixed-$U$ choice against measured end-member voltages. Appendix A gives the linear-response details and Appendix F the reference cells and $U$ values.

## 2.4.Property evaluation

### 2.4.1. Average voltage, capacity and delithiation strain

We calculate the average intercalation voltage between Li contents $y_1$ and $y_2$ from total energies referenced to Li metal [55],

$$\overline{V} = -\frac{E(\mathrm{Li}_{y_2})-E(\mathrm{Li}_{y_1})-(y_2-y_1)E(\mathrm{Li})}{(y_2-y_1)e} \tag{1}$$

where $E(\mathrm{Li}_y)$ is the energy of $\mathrm{Li}_y\mathrm{Ni}_{1-x}\mathrm{M}_x\mathrm{PO}_4$ per formula unit, $E(\mathrm{Li})$ is the energy per atom of body-centred-cubic Li and $e$ is the elementary charge [4,55]. We remove all Li from the production structure, relax the Li-free cell with the same Hubbard parameters and evaluate Eq. (1) between $y_1 = 0$ and $y_2 = y_{\mathrm{max}}$. Intermediate Li contents can give separate plateaus [15,16], so this value is an average over the full charge. The theoretical capacity and specific energy for full delithiation are

$$Q_{\mathrm{th}} = \frac{y_{\mathrm{max}}F}{3.6M_{\mathrm{w}}}, \qquad W_{\mathrm{sp}} = \overline{V}Q_{\mathrm{th}} \tag{2}$$

where $F$ is the Faraday constant and $M_{\mathrm{w}}$ the molar mass of the lithiated composition. The changes in lattice length on full delithiation give the axial strains, and the elastic constants of the lithiated cell (Section 2.4.3) convert them into a misfit stress under full axial constraint,

$$\varepsilon_i = \frac{a_i^{\mathrm{del}} - a_i^{\mathrm{lith}}}{a_i^{\mathrm{lith}}}, \qquad \sigma_i^{\mathrm{mis}} = \sum_{j=1}^{3} C_{ij}\varepsilon_j \tag{3}$$

where $a_i$ is the length of lattice vector $i$ and the superscripts denote the lithiated and delithiated cells. We report the von Mises equivalent of the six stress components, $\sigma^{\mathrm{mis}}_{\mathrm{vM}} = \{[(\sigma_1 - \sigma_2)^2 + (\sigma_2 - \sigma_3)^2 + (\sigma_3 - \sigma_1)^2]/2 + 3(\sigma_4^2 + \sigma_5^2 + \sigma_6^2)\}^{1/2}$, where $\sigma_i$ stands for $\sigma_i^{\mathrm{mis}}$. This estimate ranks compositions under the same constraint and does not predict fracture. It omits angular and shear misfit, interface orientation and elastic relaxation.

### 2.4.2. Lattice parameters and mixing energy

We compare our structures with diffraction data and earlier calculations through the lattice parameters and cell volumes in Table B.1 (Appendix B). The mixing energy relative to the host and the substituted end member is

$$\Delta E_{\mathrm{mix}}(x) = E(\mathrm{Li}_{1-\delta x}\mathrm{Ni}_{1-x}\mathrm{M}_x\mathrm{PO}_4) - (1 - x)E(\mathrm{LiNiPO}_4) - xE(\mathrm{Li}_{1-\delta}\mathrm{MPO}_4) \tag{4}$$

per formula unit, with $\mathrm{LiMPO_4}$ as the end member for $\delta = 0$ and $\mathrm{MPO_4}$ for $\delta = 1$. A positive value places the ordered cell above a mixture of the end members at zero temperature [14]. For the divalent series we fit the values to a regular-solution model, $\Delta E_{\mathrm{mix}} = \Omega x(1 - x)$, with ideal single-site configurational entropy, which gives the miscibility temperature $T_{\mathrm{c}} = \Omega/2k_{\mathrm{B}}$. We evaluate the host energy at the Ni Hubbard parameter of each series (Appendix A).

### 2.4.3. Mechanical properties

We calculate the elastic stiffness matrix $C_{ij}$ by applying three normal and three shear strains separately and relaxing the ions at each fixed strained cell [56], with strains up to ±1%, the range used for olivine $\mathrm{LiFePO_4}$ [30]. Elastic stability at zero external stress requires all eigenvalues of $C_{ij}$ to be positive, a test valid for every crystal system [57], so the smallest eigenvalue shows how far a cell is from an elastic instability. Where the strained calculations of a cell reached different electronic states, we treat its tensor as an estimate and mark it in Table B.2. Appendix B gives the moduli and anisotropy derived from these tensors.

### 2.4.4. Electronic structure and oxidation states

We compute band gaps on a $4 \times 6 \times 8$ mesh, where we take the gap from the self-consistent eigenvalues on either side of the Fermi level. The orbital-projected density of states shows which orbitals form the band edges. The eigenvalues of the occupation matrices identify the d configuration of each ion [29,58], and we use the local moments as a consistency check. We count eigenvalues above 0.5, a threshold of our choosing (Appendix E). Hybridization can move charge without changing this integer count [59], so we read the counts together with the projected states.

# 3. Results

## 3.1. Average voltage, specific energy and redox centres

The average voltage determines whether a cathode can be charged without oxidizing the electrolyte, and the theoretical specific energy shows how much energy remains once the voltage is lowered. We therefore seek a substituent that brings the 5.10 V of $LiNiPO_4$ down to or below the 4.5–4.7 V band in Fig. 3 while keeping as much of its 852 Wh $kg^{-1}$ as possible. We first test the fixed-$U$ protocol on the end members (Fig. G.1). Against plateau voltages of 3.5 V for $LiFePO_4$ [1] and 4.1 and 4.8 V for $LiMnPO_4$ and $LiCoPO_4$ [4,5], our values of 3.75, 4.01 and 4.66 V differ by 0.16 V on average. For $LiNiPO_4$, the calculated 5.10 V lies at the lower edge of the 5.1–5.3 V range between the reduction and oxidation peaks in cyclic voltammetry [10]. With composition-specific on-site $U$, Cococcioni and Marzari obtained 4.67–5.14 V for $LiMnPO_4$ [28]. Our fixed-$U$ value of 4.01 V lies closer to the measured 4.1 V, so holding $U$ fixed does not worsen this end-member voltage.

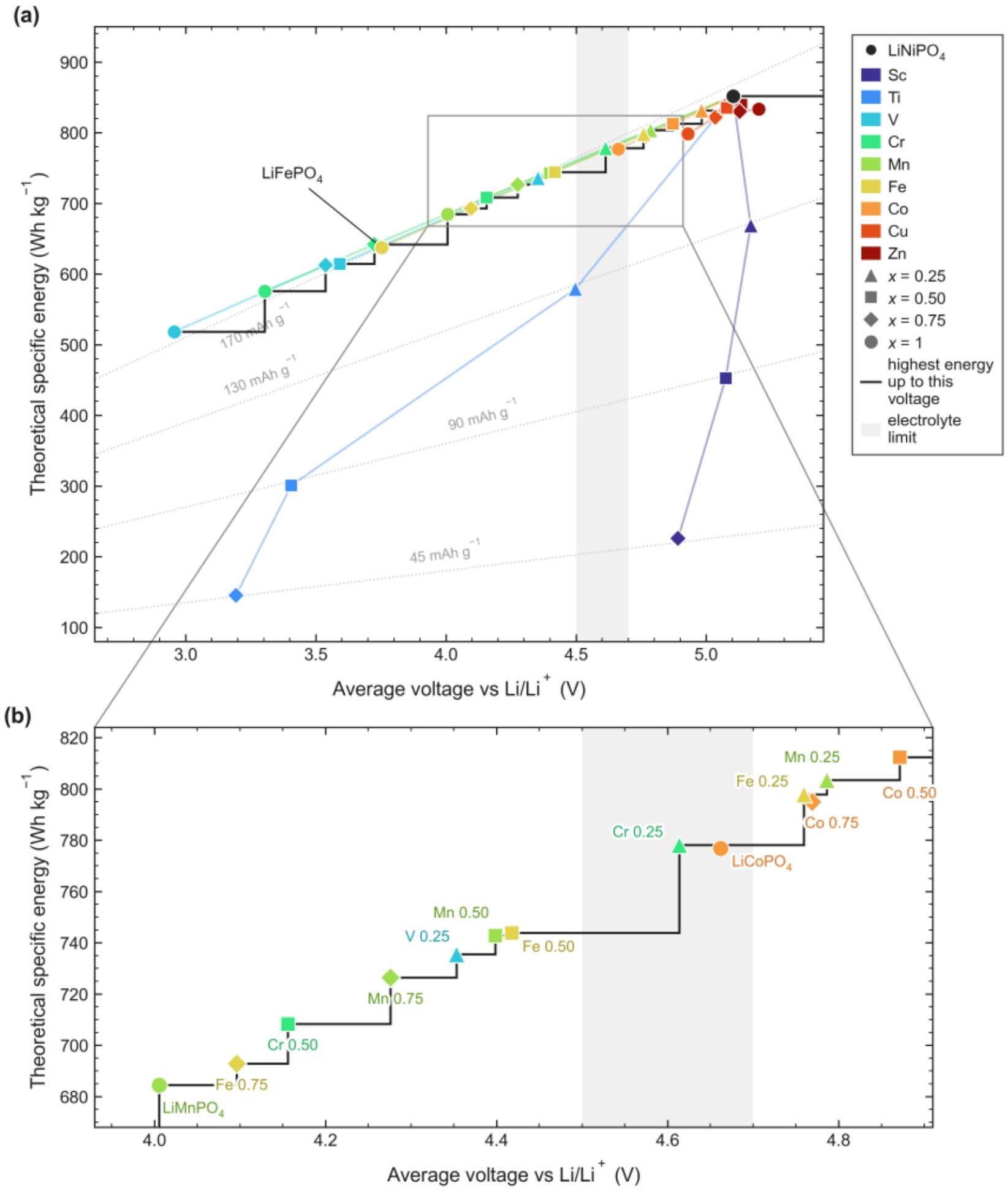

***Fig. 3.*** *Theoretical specific energy against calculated average voltage for full lithium extraction. (a) All compositions. Each line joins one substituent series to $LiNiPO_4$, marker shape gives x and dotted lines mark constant theoretical capacity. The black stepped*

*line gives the highest specific energy of any composition at or below each voltage (a running maximum over the compositions sorted by voltage), and the box marks the region enlarged in (b). (b) Compositions near the electrolyte band, labelled by substituent and x. In both panels, the grey band spans 4.5–4.7 V, from the practical limit of commercial electrolytes in long-term cycling [60] to the oxidation potential of carbonate solvents [9]. Compositions to the right of the band lie above both limits. The Li-free Sc and Ti $x = 1$ references are not shown.*

The stepped line in Fig. 3a gives the highest theoretical specific energy that any composition reaches at or below each voltage, whatever its other properties. Below the electrolyte band, three compositions lie within 9 Wh $kg^{-1}$ of each other at the top of this line (Fig. 3b). Fe at $x = 0.50$ lowers the average voltage by about 0.7 V, to 4.42 V, and stores 744 Wh $kg^{-1}$. Mn at $x = 0.50$ gives 4.40 V and 743 Wh $kg^{-1}$, and V at $x = 0.25$ follows closely. These differences are smaller than the 0.16 V average deviation of our end-member voltages from experiment, about 27 Wh $kg^{-1}$ at this capacity, so voltage and specific energy alone do not rank the three. All three keep the full Li inventory and retain 86–87% of the host value, and Fe at $x = 0.50$ stores 17% more than the 638 Wh $kg^{-1}$ of $LiFePO_4$ computed the same way. Cr at $x = 0.25$ stores 778 Wh $kg^{-1}$ inside the band, and Fe and Mn at $x = 0.25$ store 798–803 Wh $kg^{-1}$ within 0.1 V above it. Toward lower voltage the line passes through Mn at $x = 0.75$, Cr at $x = 0.50$ and Fe at $x = 0.75$ before it reaches $LiMnPO_4$. Ti also lowers the voltage, but its compensating Li vacancies cut the theoretical capacity to 88 mAh $g^{-1}$ at $x = 0.50$, and Sc stays near 5 V. Co, Cu and Zn stay above 4.7 V up to $x = 0.75$.

These specific energies assume that all the Li is removed. If the Fe and Ni couples stay as far apart as in $LiFePO_4$ and $LiNiPO_4$, about half the capacity of $LiNi_{0.50}Fe_{0.50}PO_4$ would still come from Ni near 5.1 V, so only a measured voltage profile can show how much lies below the electrolyte limit. On full delithiation the projected occupations change on Fe, where six eigenvalues above 0.5 become five, and on V, where three become one. Ni keeps eight even in $NiPO_4$, where the removed charge is shared with oxygen (Appendix E), consistent with charge self-regulation [59].

## 3.2.Miscibility of the substituted olivines

A substituent that lowers the voltage helps only if it dissolves in $LiNiPO_4$ during synthesis. A low mixing energy lets the substituent stay in the olivine lattice at the synthesis temperature instead of forming a separate phase. Among the substituents that lower the voltage, V and Fe mix at the lowest cost (Fig. 4a). At $x = 0.50$ their mixing energies are 13 and 20 meV per formula unit, against 38 meV for Mn and 45 meV for Cr. Co mixes almost ideally, at less than 4 meV per formula unit (Appendix C). The regular-solution fits give miscibility temperatures of about 310 K for V, 460 K for Fe, 870 K for Mn and 1090 K for Cr (Fig. 4b). Fe lies far below the 700–850 °C used to make $LiNiPO_4$ and its substituted forms, Mn about 100 K below that range and Cr inside it. The largest values belong to Mn and Cr, whose end members differ most in volume from $LiNiPO_4$.

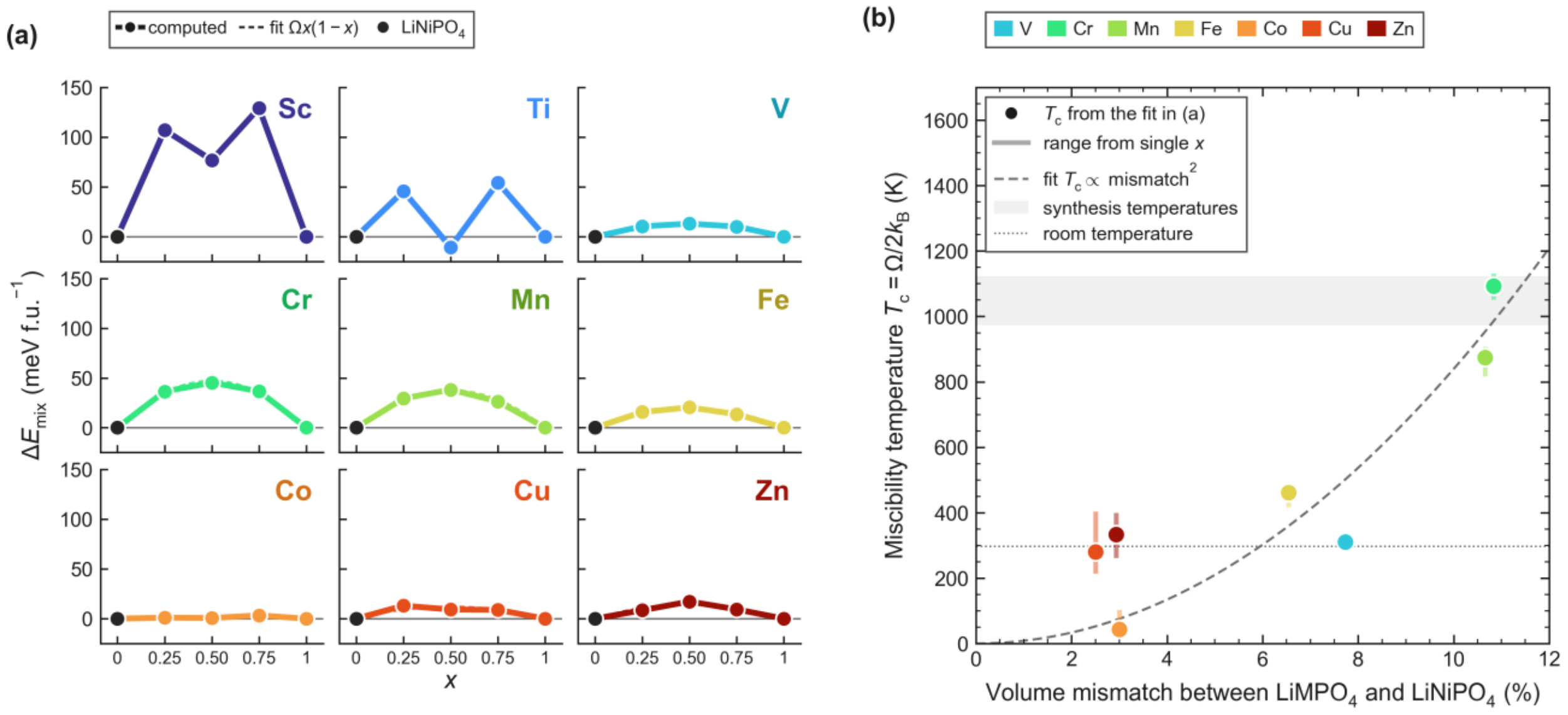

***Fig. 4.*** *Mixing within the lithiated olivine phase. (a) Mixing energies of the selected ordered cells relative to the end members, with regular-solution fits $\Omega x(1 - x)$ (dashed) for the divalent series. We reference Sc and Ti to the Li-free $ScPO_4$ and $TiPO_4$ cells. (b) Miscibility temperature $T_c = \Omega/2k_B$, with $\Omega$ from the least-squares fits in (a), against the volume mismatch between $LiMPO_4$ and $LiNiPO_4$. Error bars span the $T_c$ values obtained from each composition separately, and the dashed curve is a least-squares fit proportional to the squared mismatch, the form expected for an elastic misfit energy. The dotted line marks room temperature, and the grey band spans reported synthesis temperatures of $LiNiPO_4$ and substituted $LiNiPO_4$ [20,34,35,61,62].*

The fitted temperatures compare the olivine phase across substituents. They are not phase boundaries, which would require sampling chemical disorder and competing phases. Where experiments exist, the trend agrees. Qing et al. obtained single-phase, carbon-free $LiNi_{1-x}Fe_xPO_4$ at $x$ = 0.2, 0.4, 0.6 and 0.8 by firing at 650 °C (923 K) in Ar [21], well above our Fe miscibility temperature of about 460 K. A calculation with special quasirandom structures (SQS) placed the Fe–Ni miscibility-gap temperature at 320 K, below the 760 K of Mn–Ni [14]. The Sc and Ti cells carry Li vacancies on a second sublattice, so the single-sublattice fit applies only to the divalent series. Their mixing energies are also referenced to the hypothetical Li-free $ScPO_4$ and $TiPO_4$ cells, so the large Sc values and the negative Ti value at $x = 0.50$ in Fig. 4a do not compare directly with the divalent series. For Ti, air-fired $Li(Ni_{1-x}Ti_x)PO_4$ prepared from $TiO_2$ without Li compensation contained a secondary phase from $x = 0.05$ to 0.20 [63].

## 3.3.Structural change on full delithiation

Olivine electrodes cycle through two coexisting phases, so the volume difference between the lithiated and delithiated phases sets the misfit strain at the boundary between them inside each electrode particle. A smaller misfit eases strain accommodation during cycling [18]. We aim for a change no larger than that of the host. $LiNiPO_4$ contracts by 6.5% in volume on full Li extraction, mainly along $a$ and $b$ (Fig. G.2). For $LiFePO_4$ and $LiMnPO_4$, we obtain 4.7% and 6.6%, below the measured 6.5–6.9% and 9.0–10.8% [1,4,18]. The calculation thus underestimates the contraction but keeps the order of the two, so we use the calculated values to compare the cells with each other rather than to predict the measured change. Fe and V keep a similar contraction up to $x = 0.50$, with 6.1% and 7.3% at $x = 0.50$. Mn contracts by 10% at $x = 0.50$ and the Cr end member by 14%, so these cells would face a larger misfit. The Cu-rich cells expand on Li removal, mainly along $c$ (Fig. G.2b).

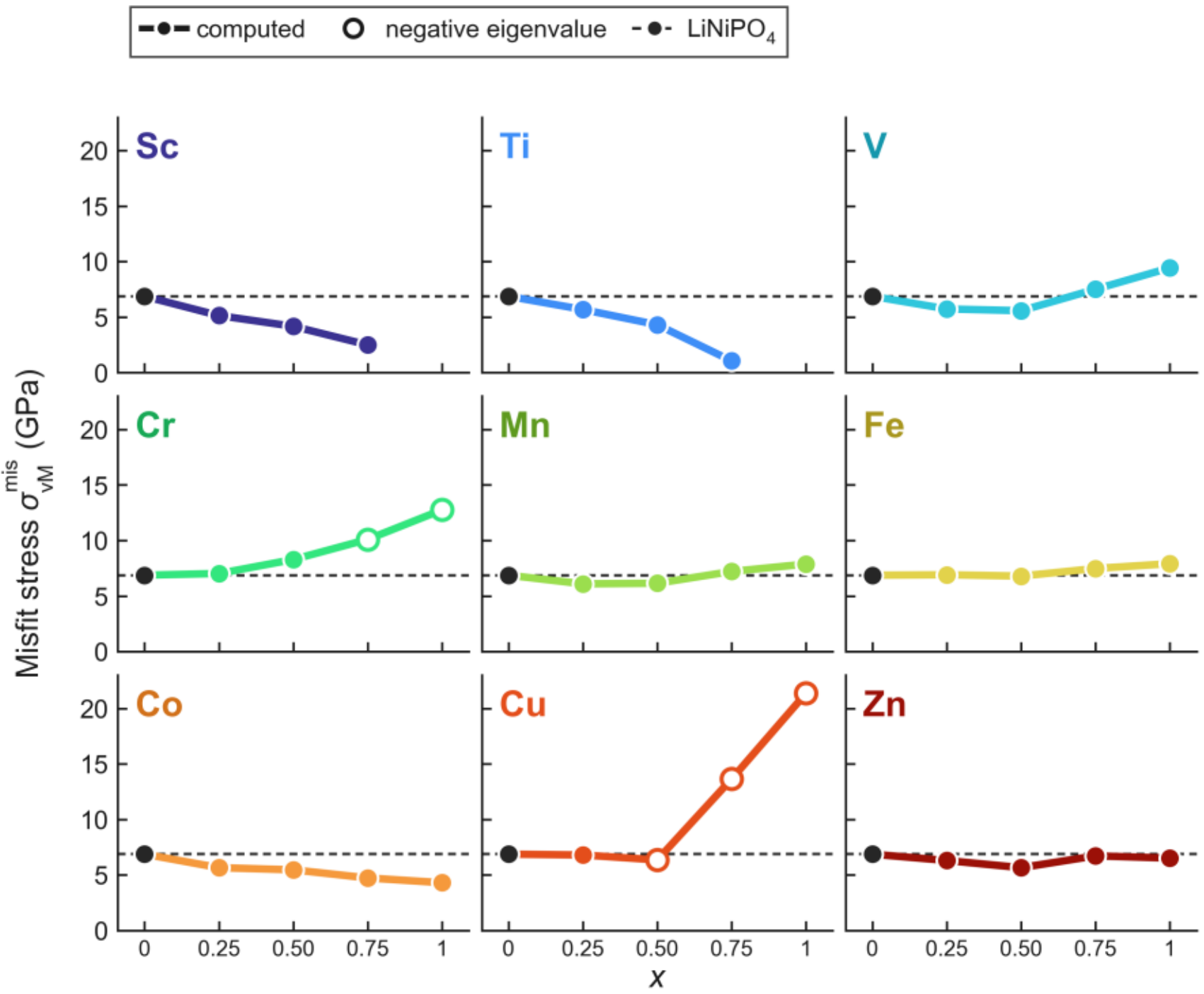

***Fig. 5.*** *Von Mises equivalent of the misfit stress for full delithiation, from the axial strains and the lithiated elastic constants (Eq. (3)). Each panel compares one series with $LiNiPO_4$ (dashed line, 6.9 GPa). Hollow symbols indicate negative fitted elastic eigenvalues.*

Volume alone ignores how stiff each lattice is. Combining the axial strains with the lithiated elastic constants gives a misfit stress of 6.9 GPa for $LiNiPO_4$ and 6.8 GPa for Fe at $x = 0.50$ (Fig. 5). The V cells at $x = 0.25$ and 0.50 give about 5.7 GPa. Cr rises to 8.3 GPa at $x = 0.50$ and 12.8 GPa in $LiCrPO_4$, and the Cu-rich cells reach 14–21 GPa. Mn stays between 6.1 and 7.9 GPa because its softer lattice offsets its larger contraction.

## 3.4.Elastic stability

A crystal is elastically stable when every small homogeneous strain raises its energy, that is, when all eigenvalues of its stiffness matrix are positive (Born criterion [57], Section 2.4.3). We prefer a smallest stiffness eigenvalue close to the 60 GPa of $LiNiPO_4$, which keeps the substituted lattice about as far from an elastic instability as the host. A negative value means the ordered structure would distort on its own, which makes it a poor host for cycling. Most lithiated cells stay positive (Fig. 6). Fe at $x = 0.50$ keeps about 49 GPa, 82% of the host value. V at $x = 0.50$ keeps 52 GPa. All Sc cells stay stable, with smallest eigenvalues of 31–44 GPa. Zhang et al. found Sc-substituted $LiNiPO_4$ at $x = 0.25$ mechanically unstable, but their cell had neither the Li vacancy that balances $Sc^{3+}$ nor a Hubbard term [26]. The charge model and the Hubbard term can therefore change which substituents a screen rejects. The Cr cells at $x \geq 0.75$ and the Cu cells at $x \geq 0.50$ have a negative eigenvalue. The Cu $x = 0.50$ value is only −6 GPa. It comes from the shear coupling $C_{46}$ (−35 GPa), which vanishes in orthorhombic cells and appears here because the ordered substitution lowers the symmetry. Its sign should be confirmed with strained calculations that all reach one electronic state and with a calculation along that deformation. Experiments also found integrating these substituents difficult. Attempts to make $LiCr^{II}PO_4$ produced other phases [50], and $LiNi_{1-x}Cu_xPO_4$ samples showed unidentified impurity peaks [64].

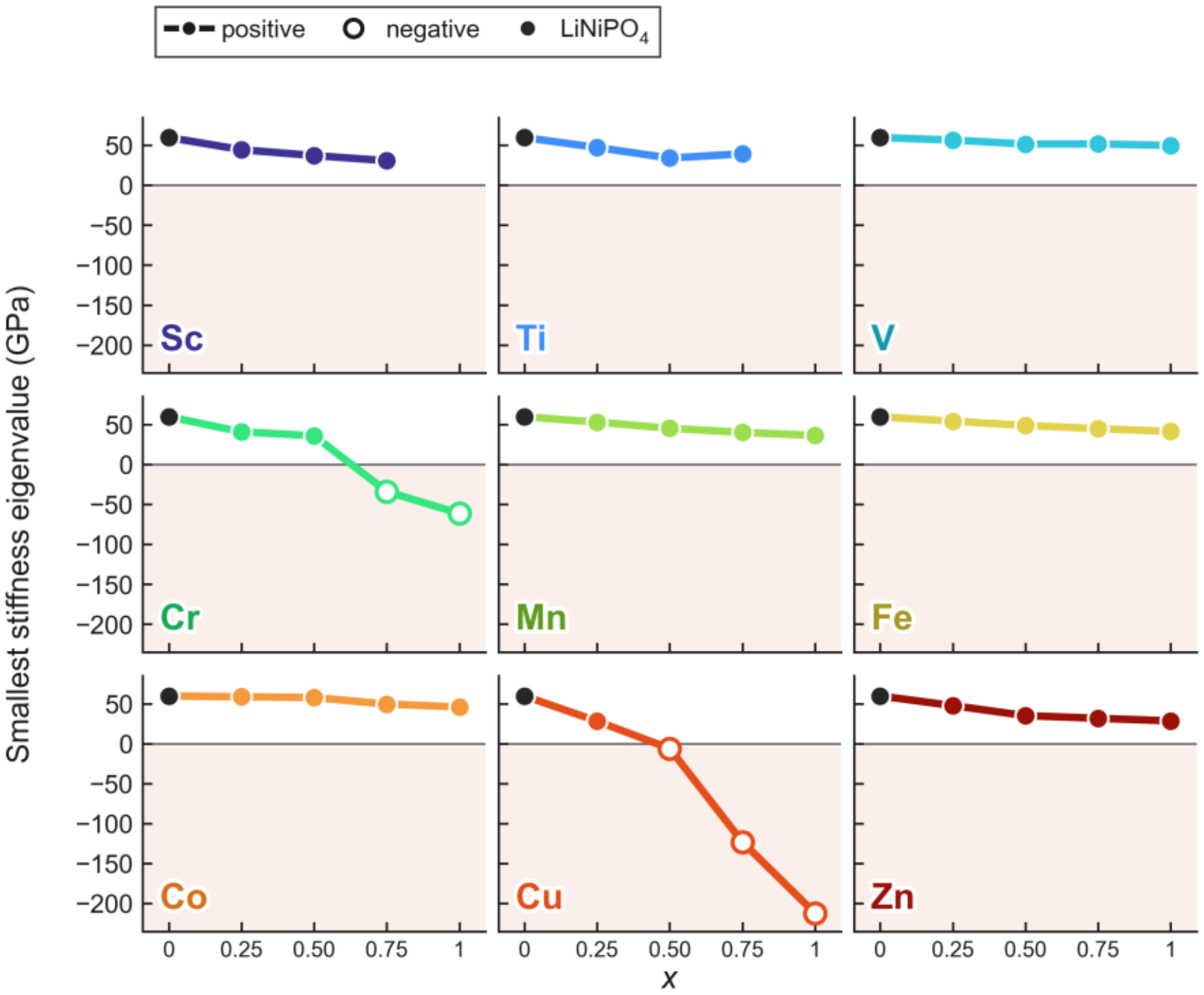

***Fig. 6.*** *Smallest eigenvalue of the relaxed-ion stiffness matrix of each lithiated cell. The shaded region marks negative values, and each panel repeats $LiNiPO_4$ (59.7 GPa) for comparison. We omit the Li-free $ScPO_4$ and $TiPO_4$ references.*

The bulk and shear moduli, the Pugh ratio [65] and a model fracture toughness [66] change little among the stable cells (Fig. G.3, Table B.2). The Hill bulk modulus falls from 107 GPa in $LiNiPO_4$ to 102 GPa at Fe $x = 0.50$ and the shear modulus from 65 to 56 GPa. For $LiFePO_4$, our axial moduli agree within 6% with an earlier GGA+U calculation [30]. Because these descriptors do not separate the candidates, we report them in the appendix.

## 3.5.Electronic structure

The electronic structure shows which states empty first on charging, and therefore which substituents can lower the voltage. In $LiNiPO_4$ the gap is 3.65 eV, and the top of the valence band mixes O 2p and Ni 3d states. V, Cr, Mn and Fe add occupied d states at or above this edge and narrow the gap to 2.1–3.0 eV for $x \leq 0.75$ (Fig. 7). These states lose electrons before Ni does, which is why these four substituents lower the voltage. We therefore look for a gap narrowed from the valence side by occupied substituent states. Cu narrows the gap to about 1.7 eV from the other side, through an empty Cu d state below the Ni conduction band, and so has little effect on the voltage. Co and Zn leave the gap near 3.5 eV. Figure G.4 gives the projected density of states of every lithiated cell, and Appendix D gives band-transport descriptors.

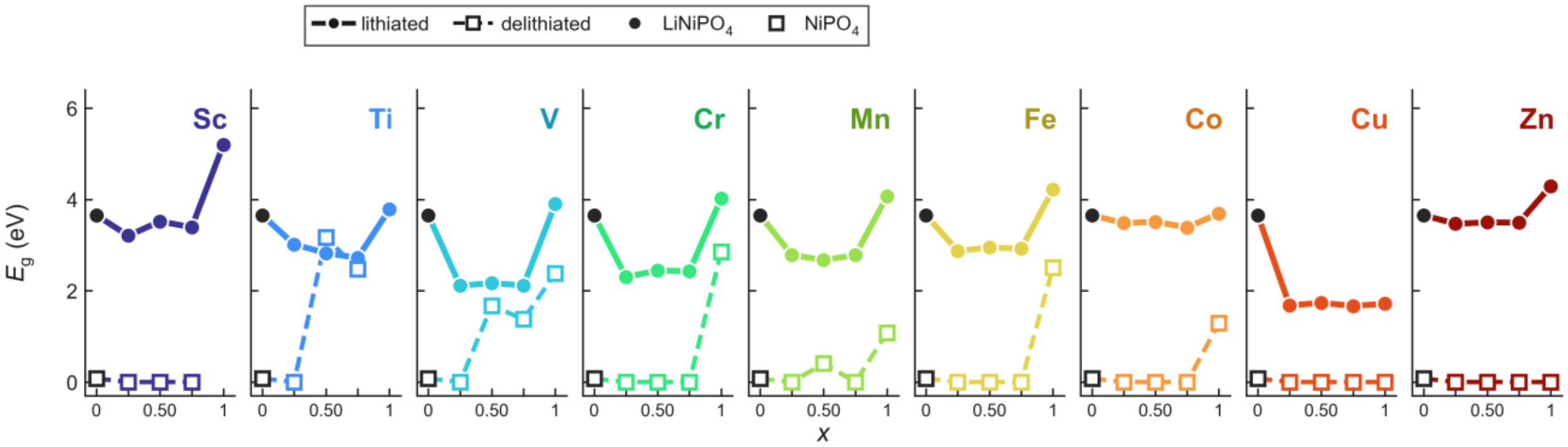

***Fig. 7.*** *Calculated band gaps $E_g$ of the lithiated (solid) and fully delithiated (dashed) cells, with $LiNiPO_4$ and $NiPO_4$ repeated in every panel. We plot gaps below 0.05 eV at zero. The $x = 1$ Sc and Ti points are the Li-free $ScPO_4$ and $TiPO_4$ references.*

## 4. Discussion and conclusions

The best substituent depends on the material design objective. In these calculations, to bring the average voltage down to or below the electrolyte band without losing Li, Fe and Mn need $x = 0.50$, whereas V and Cr reach it at $x = 0.25$ (Fig. 3). At $x = 0.50$, Fe and V pass every calculated criterion, but V then stores less energy than $LiFePO_4$ when computed the same way. Mn matches Fe in voltage and specific energy but mixes at almost twice the cost and contracts by 10%. At $x = 0.25$, V nearly matches the specific energy of Fe at $x = 0.50$, with the lowest mixing energy and misfit stress of these four substituents. Cr mixes at the highest cost of the divalent series and is elastically unstable at $x \geq 0.75$, and Li vacancies cut the capacity of Ti and Sc. Fe-containing compositions are therefore our first choice for voltage-profile calculations and experiments, and V-containing compositions are worth pursuing only if their oxidation state can be controlled.

With an electrolyte stable near 5 V, the design objective becomes maintaining the specific energy while easing synthesis, and Co then fits best. Up to $x = 0.75$ it keeps 795–831 Wh $kg^{-1}$, mixes almost ideally and lowers the misfit stress, and at $x \leq 0.50$ its smallest stiffness eigenvalue stays closest to the host. Single-phase $LiNi_{1-x}Co_xPO_4$ has been made across $0 \leq x \leq 1$ [19,20], but its measured capacity came mostly from the Co couple near 4.7 V [3,12]. Zn reaches a similar specific energy only on paper. $Zn^{2+}$ is not oxidized (Appendix E), so full delithiation must take the extra charge from the Ni–O states.

Experiments below $x = 0.25$ also find more than one useful substituent. $LiNi_{0.94}Fe_{0.06}PO_4$ delivered 63.8 mAh $g^{-1}$, against 28.5 mAh $g^{-1}$ for $LiNiPO_4$ [22], and $LiNi_{0.90}Mn_{0.10}PO_4$ delivered 94.2 mAh $g^{-1}$ with less polarization than $LiNiPO_4$ [23]. Both studies attribute the gains to conductivity and Li transport. Our average voltages do not describe these properties, so these results do not test our ranking directly. Ti- and Cu-substituted samples, in contrast, were not phase-pure (Sections 3.2 and 3.4). A composition series from dilute Fe, Mn or V toward $x = 0.50$, with phase identification and voltage profiles, would show how much of each substituent enters the olivine and whether the Ni couple moves below the electrolyte limit. Disordered larger cells would test whether the dilute response follows our trends.

We compared nine 3d substituents in ordered $LiNiPO_4$ cells with one DFT+U protocol, evaluating each first by voltage and capacity and then by mixing, misfit and elastic stability. Fe gives the best balance. Replacing half the Ni lowers the average voltage from 5.10 to 4.42 V and keeps 744 Wh $kg^{-1}$ for full delithiation, at a lower mixing cost than Mn or Cr and with a volume change close to that of the host.

V lowers the voltage further if $V^{2+}$ survives synthesis, the Li vacancies that compensate $Sc^{3+}$ and $Ti^{3+}$ cut the capacity, and Cr- and Cu-rich ordered cells are elastically unstable. The voltage falls with V, Cr, Mn and Fe because these substituents add occupied d states at or above the valence-band edge of $LiNiPO_4$, which empty before the Ni states on charging. The question for experiment is how much of the capacity of $LiNi_{1-x}Fe_xPO_4$ near $x = 0.50$ lies below the electrolyte limit, which a measured voltage profile would answer.

# Appendix A. Computational details and convergence

We test the wavefunction cutoff between 30 and 110 Ry and the $k$-point mesh between $2 \times 4 \times 5$ and $4 \times 6 \times 7$ for every substituent at each $x$ (Fig. A.1). Relative to the largest cutoff and the densest mesh, the production settings of Section 2.1 change the total energy by at most 1.2 meV per atom, counted with the actual number of atoms in Li-vacancy cells. We use a charge-density cutoff of 900 Ry, and 1100 Ry for the Fe cells at $x = 0.25$, 0.75 and 1. These values meet the SSSP recommendation for every element [40,41].

We determine the space group from the relaxed coordinates with spglib [67] using a tolerance of 0.01 Å. The host and the lithiated $x = 1$ cells retain Pnma. For the divalent series, ordered substitution gives Pm at $x = 0.25$ and 0.75, and $P2_1/m$ or $Pmc2_1$ at $x = 0.50$. The intermediate Sc and Ti cells with Li vacancies are triclinic, except Ti at $x = 0.75$ (Pm). The cell angles deviate by up to 2° from 90° in lithiated cells and up to 3° in Li-free cells.

In the linear-response calculation of the Hubbard parameters, we apply a small potential shift $\varphi_J$ to the d states of site $J$, and the change of the projected occupation $n_I$ of every site $I$ defines the interacting and bare response matrices,

$$\chi_{IJ} = \frac{\partial^2 E}{\partial \varphi_I \partial \varphi_J} = \frac{\partial n_I}{\partial \varphi_J}, \quad \chi_{0,IJ} = \frac{\partial n_I}{\partial \varphi_J^{\mathrm{KS}}} \tag{A.1}$$

where we evaluate the bare (Kohn–Sham) response before the density re-screens the perturbation, so that subtracting it in Eq. (A.4) removes the rehybridization already described by the band structure. In DFPT, we express an isolated-site perturbation as monochromatic components in the primitive cell and approach the isolated-site limit through $q$-point sampling [32,52]. We average the site-dependent parameters over the $N_{\mathrm{Ni}} = 4 - n$ Ni sites and the $n$ substituent sites,

$$\overline{U}_{\mathrm{Ni}} = \frac{1}{N_{\mathrm{Ni}}} \sum_{i=1}^{N_{\mathrm{Ni}}} U_{\mathrm{Ni},i}, \quad \overline{U}_{\mathrm{M}} = \frac{1}{n} \sum_{j=1}^{n} U_{\mathrm{M},j} \tag{A.2}$$

For the host energy in Eq. (4) at the $\bar{U}_{\mathrm{Ni}}$ of each series, we expand $E(\mathrm{LiNiPO_4})$ to second order in $U$ around the host value. The first derivative is the Hellmann–Feynman term $\mathrm{d}E/\mathrm{d}U = E_{\mathrm{Hub}}/U$, and the second derivative comes from two host calculations at different $U$.

The rotationally invariant form of Dudarev et al. [51] uses $U_{\mathrm{eff}} = U - J$ to correct the semilocal functional's tendency to overdelocalize the 3d states [4,68]. The energy correction is

$$E_{\mathrm{DFT}+U} = E_{\mathrm{DFT}} + \frac{U_{\mathrm{eff}}}{2} \sum_{I,\sigma} \mathrm{Tr}\left[n^{I\sigma}(1 - n^{I\sigma})\right] \tag{A.3}$$

Here $n^{I\sigma}$ is the site- and spin-resolved occupation matrix. We evaluate the effective Hubbard parameter for each site from the bare and interacting response matrices [31,32,52,53] as

$$U_I = \left(\chi_0^{-1} - \chi^{-1}\right)_{II} \tag{A.4}$$

We perturb Ni and substituent sites separately. As in Ref. [28], we iterate the geometry and $U$ of the host and of the $x = 0.25$ reference cells listed in the notes to Table F.1 until $U$ converges. Intersite terms and the choice of $U$ can both affect olivine voltages [28,29].

We obtain $C_{ij} = \partial\sigma_i/\partial e_j$ from a second-order fit of stress against strain for each strain component of Section 2.4.3. We use Voigt notation with doubled tensor shear strains in the engineering-shear components. For a test cell our implementation reproduces the elastic constants from thermo_pw [56] within $10^{-5}$ kbar.

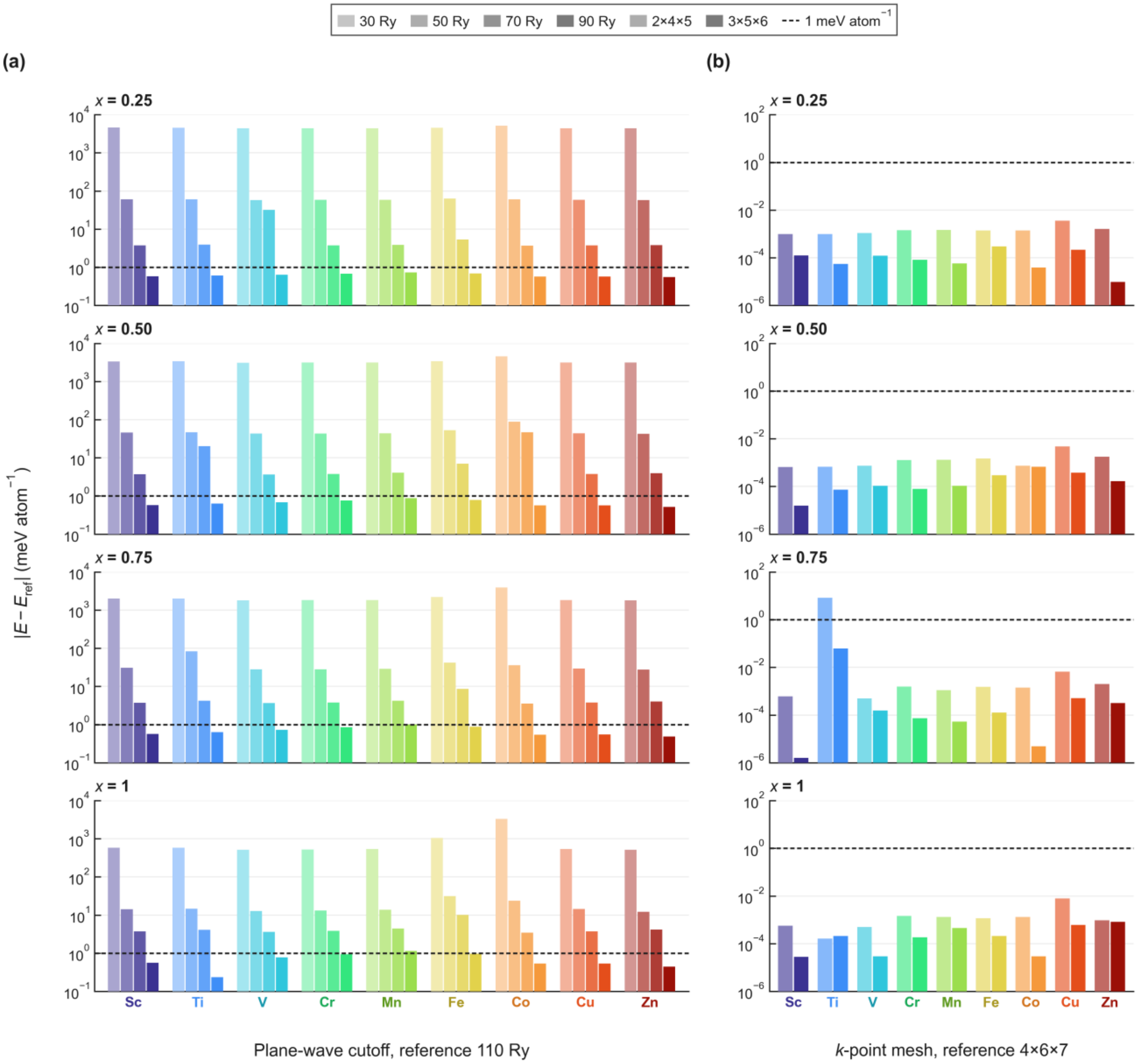

***Fig. A.1.*** *Convergence of the total energy with (a) the wavefunction cutoff, relative to 110 Ry, and (b) the k-point mesh, relative to $4 \times 6 \times 7$, for $x$ = 0.25, 0.50, 0.75 and 1 (rows). Energies are per atom of each cell, and the dashed line marks 1 meV per atom. The darkest bars mark the selected settings.*

## Appendix B. Lattice parameters and elastic anisotropy

Table B.1 lists the lattice parameters and volumes of all lithiated and fully delithiated cells, together with the available experimental values and earlier DFT+U results.

***Table B.1.** Lattice parameters a, b, c (Å) and cell volume V ($Å^3$, four formula units) of the relaxed lithiated and fully delithiated cells, compared with experiment and with earlier DFT+U calculations.*

| **Cell** | **Lithiated** | | | | **Delithiated** | | | |
|---|---|---|---|---|---|---|---|---|
| | ***a*** | ***b*** | ***c*** | ***V*** | ***a*** | ***b*** | ***c*** | ***V*** |
| $LiNiPO_4$ (this work) | 10.034 | 5.835 | 4.683 | 274.1 | 9.602 | 5.640 | 4.730 | 256.2 |
| Exp. [36] | 10.032 | 5.854 | 4.677 | 274.6 | – | – | – | – |
| PBEsol+U [69] | 10.07 | 5.86 | 4.67 | 275.6 | 9.76 | 5.65 | 4.74 | 261.4 |
| PBE+U [14][a] | 10.10 | 5.91 | 4.71 | 281.1 | 9.97 | 5.77 | 4.82 | 277.3 |
| GGA+U [4] | 10.12 | 5.90 | 4.73 | 282.4 | 9.92 | 5.82 | 4.84 | 279.4 |
| $Li_{1-x}Ni_{1-x}Sc_xPO_4$ | | | | | | | | |
| $x = 0.25$ | 10.142 | 5.890 | 4.729 | 282.4 | 9.898 | 5.744 | 4.798 | 272.8 |
| $x = 0.50$ | 10.209 | 5.938 | 4.800 | 291.0 | 9.993 | 5.850 | 4.886 | 285.6 |
| $x = 0.75$ | 10.274 | 5.999 | 4.890 | 301.3 | 10.141 | 5.947 | 4.982 | 300.5 |
| $x = 1$ ($ScPO_4$) | 10.292 | 6.037 | 5.064 | 314.7 | n/a | n/a | n/a | n/a |
| $Li_{1-x}Ni_{1-x}Ti_xPO_4$ | | | | | | | | |
| $x = 0.25$ | 10.085 | 5.865 | 4.710 | 278.5 | 9.734 | 5.722 | 4.769 | 265.6 |
| $x = 0.50$ | 10.121 | 5.884 | 4.744 | 282.5 | 9.863 | 5.787 | 4.825 | 275.4 |
| $x = 0.75$ | 10.052 | 5.843 | 4.862 | 285.4 | 9.938 | 5.832 | 4.886 | 283.2 |
| $x = 1$ ($TiPO_4$) | 10.105 | 5.906 | 4.818 | 287.5 | n/a | n/a | n/a | n/a |
| $LiNi_{1-x}V_xPO_4$ | | | | | | | | |
| $x = 0.25$ | 10.129 | 5.876 | 4.692 | 279.2 | 9.689 | 5.689 | 4.719 | 260.1 |
| $x = 0.50$ | 10.217 | 5.921 | 4.702 | 284.5 | 9.780 | 5.707 | 4.727 | 263.8 |
| $x = 0.75$ | 10.318 | 5.966 | 4.708 | 289.9 | 9.972 | 5.844 | 4.862 | 283.0 |
| $x = 1$ ($LiVPO_4$) | 10.419 | 6.012 | 4.715 | 295.3 | 9.975 | 5.771 | 4.892 | 281.6 |
| $LiNi_{1-x}Cr_xPO_4$ | | | | | | | | |
| $x = 0.25$ | 10.077 | 5.946 | 4.699 | 281.5 | 9.675 | 5.653 | 4.739 | 259.2 |
| $x = 0.50$ | 10.113 | 6.059 | 4.716 | 289.0 | 9.750 | 5.632 | 4.755 | 261.1 |
| $x = 0.75$ | 10.148 | 6.187 | 4.725 | 296.6 | 9.753 | 5.640 | 4.741 | 260.8 |
| $x = 1$ ($LiCrPO_4$) | 10.198 | 6.288 | 4.738 | 303.8 | 9.799 | 5.643 | 4.738 | 262.0 |
| $LiNi_{1-x}Mn_xPO_4$ | | | | | | | | |
| $x = 0.25$ | 10.152 | 5.900 | 4.699 | 281.4 | 9.671 | 5.642 | 4.706 | 256.8 |
| PBEsol+U [69] | 10.21 | 5.94 | 4.70 | 285.0 | – | – | – | 265.7 |
| $x = 0.50$ | 10.269 | 5.966 | 4.715 | 288.9 | 9.738 | 5.661 | 4.708 | 259.5 |
| PBEsol+U [69] | 10.35 | 6.00 | 4.71 | 292.5 | – | – | – | 273.9 |
| $x = 0.75$ | 10.371 | 6.037 | 4.728 | 296.0 | 9.719 | 5.838 | 4.787 | 271.6 |
| PBEsol+U [69] | 10.46 | 6.08 | 4.73 | 300.8 | – | – | – | 279.2 |
| $x = 1$ ($LiMnPO_4$) | 10.482 | 6.105 | 4.741 | 303.3 | 9.768 | 5.976 | 4.855 | 283.4 |
| Exp. [4][b] | 10.44 | 6.09 | 4.75 | 302.0 | 9.69 | 5.93 | 4.78 | 274.7 |
| PBEsol+U [69] | 10.54 | 6.14 | 4.74 | 306.8 | 9.85 | 6.05 | 4.90 | 292.0 |
| GGA+U [4] | 10.62 | 6.17 | 4.80 | 314.5 | 9.98 | 6.07 | 4.96 | 300.5 |
| $LiNi_{1-x}Fe_xPO_4$ | | | | | | | | |
| $x = 0.25$ | 10.105 | 5.883 | 4.687 | 278.6 | 9.680 | 5.694 | 4.751 | 261.9 |
| $x = 0.50$ | 10.179 | 5.929 | 4.693 | 283.2 | 9.738 | 5.735 | 4.760 | 265.9 |
| $x = 0.75$ | 10.252 | 5.973 | 4.697 | 287.6 | 9.839 | 5.777 | 4.799 | 272.8 |
| $x = 1$ ($LiFePO_4$) | 10.329 | 6.014 | 4.702 | 292.1 | 9.910 | 5.821 | 4.825 | 278.3 |
| Exp. [1] | 10.334 | 6.008 | 4.693 | 291.4 | 9.821 | 5.792 | 4.788 | 272.4 |
| PBEsol+U [69] | 10.41 | 6.04 | 4.73 | 297.4 | 9.94 | 5.88 | 4.86 | 284.1 |
| GGA+U [4] | 10.42 | 6.07 | 4.76 | 301.1 | 9.99 | 5.88 | 4.87 | 286.1 |
| $LiNi_{1-x}Co_xPO_4$ | | | | | | | | |
| $x = 0.25$ | 10.054 | 5.855 | 4.690 | 276.1 | 9.668 | 5.679 | 4.722 | 259.2 |

| Cell | Lithiated | | | | Delithiated | | | |
|---|---|---|---|---|---|---|---|---|
| | ***a*** | ***b*** | ***c*** | ***V*** | ***a*** | ***b*** | ***c*** | ***V*** |
| $x = 0.50$ | 10.072 | 5.877 | 4.697 | 278.1 | 9.717 | 5.702 | 4.715 | 261.2 |
| Exp. [70][c] | 10.116 | 5.891 | 4.690 | 279.5 | – | – | – | – |
| $x = 0.75$ | 10.185 | 5.866 | 4.691 | 280.2 | 9.784 | 5.719 | 4.708 | 263.4 |
| $x = 1$ ($LiCoPO_4$) | 10.239 | 5.875 | 4.694 | 282.4 | 9.829 | 5.727 | 4.698 | 264.4 |
| Exp. [20] | 10.205 | 5.923 | 4.700 | 284.1 | – | – | – | – |
| Exp. [4][d] | – | – | – | – | 10.09 | 5.85 | 4.72 | 278.7 |
| GGA+U [4] | 10.33 | 5.97 | 4.76 | 293.6 | 9.98 | 5.78 | 4.74 | 273.4 |
| $LiNi_{1-x}Cu_xPO_4$ | | | | | | | | |
| $x = 0.25$ | 9.969 | 5.907 | 4.687 | 276.0 | 9.643 | 5.689 | 4.745 | 260.3 |
| $x = 0.50$ | 9.910 | 5.968 | 4.696 | 277.6 | 9.671 | 5.752 | 4.750 | 264.2 |
| Exp. [64][e] | 10.034 | 5.888 | 4.716 | 278.7 | – | – | – | – |
| $x = 0.75$ | 9.852 | 6.036 | 4.700 | 279.5 | 9.982 | 5.961 | 5.107 | 303.5 |
| $x = 1$ ($LiCuPO_4$) | 9.801 | 6.091 | 4.707 | 281.0 | 9.914 | 6.009 | 5.383 | 320.7 |
| $LiNi_{1-x}Zn_xPO_4$ | | | | | | | | |
| $x = 0.25$ | 10.058 | 5.857 | 4.686 | 276.0 | 9.718 | 5.682 | 4.744 | 261.9 |
| $x = 0.50$ | 10.068 | 5.878 | 4.692 | 277.7 | 9.823 | 5.706 | 4.747 | 266.1 |
| $x = 0.75$ | 10.120 | 5.893 | 4.694 | 279.9 | 9.885 | 5.784 | 4.816 | 275.3 |
| $x = 1$ ($LiZnPO_4$) | 10.181 | 5.898 | 4.699 | 282.2 | 9.926 | 5.901 | 4.859 | 284.6 |

We use the Pnma setting ($a > b > c$). The lithiated conventional cells have 28 atoms for divalent substitution and $28 - 4x$ atoms for vacancy-compensated Sc and Ti substitution. The fully delithiated cells contain 24 atoms. We report the lengths of the relaxed cell vectors and the cell volume. Indented rows give literature data for the matching compositions. The PBEsol+U values in Ref. [69] use $U = 5.5$ eV (Ni), 4.5 eV (Mn) and 3.5 eV (Fe) with ferromagnetic order.

[a] $V$ computed here from the published $a$, $b$ and $c$.

[b] Experimental values as compiled in [4] from the original diffraction studies.

[c] Nominal $x = 0.50$, with a Co fraction of 0.478 measured by X-ray fluorescence.

[d] Delithiated olivine phase in a $LiCoPO_4$ electrode charged to 5.3 V, coexisting with a Li-rich phase [5], listed as $CoPO_4$ in [4].

[e] Sample with unidentified impurity peaks [64].

n/a, no Li to remove.

Table B.2 lists the elastic anisotropy. $LiNiPO_4$ has $A^U = 0.08$ and axial moduli of 145, 152 and 194 GPa along $a$, $b$ and $c$. In the 29 substituted cells, $A^U$ ranges from 0.06 to 0.67. The $c$ axis is stiffest in 25 cells and $a$ is softest in 25. The softest axis also has the largest delithiation contraction in 22 cells. We use the pseudo-orthorhombic convention defined in the caption. For $LiFePO_4$, $a$ is the softest axis, as in Maxisch and Ceder [30].

The Voigt and Reuss bounds [71,72] give the Hill bulk and shear moduli through their arithmetic averages [73]. We report the Pugh ratio $B/G$ [65] and the fracture toughness estimated using the model of Niu et al. [66]. The latter uses the moduli and the volume per atom. These descriptors characterize the fitted response to strain.

$$B_H = \frac{1}{2}(B_V + B_R), \quad G_H = \frac{1}{2}(G_V + G_R) \tag{B.1}$$

***Table B.2.*** *Elastic anisotropy of lithiated cells with positive fitted stiffness eigenvalues. $A^U = 5G_V/G_R + B_V/B_R - 6$ is the universal anisotropy index [74]. We report $E_a$, $E_b$ and $E_c$ as $1/S_{11}$, $1/S_{22}$ and $1/S_{33}$ in the tensor frame, where $S = C^{-1}$. These are moduli along the lattice axes for orthorhombic cells and pseudo-orthorhombic axial descriptors for oblique cells. The last columns identify the*

*softest descriptor and the axis with the largest length contraction (Table B.1). We omit Cr at $x \geq 0.75$ and Cu at $x \geq 0.50$ because their fitted tensors have negative eigenvalues.*

| **Cell** | $A^{U}$ | **Young modulus (GPa)** | | | **Axis** | |
|---|---|---|---|---|---|---|
| | | $E_a$ | $E_b$ | $E_c$ | **softest** | **largest contraction** |
| $LiNiPO_4$ (this work) | 0.08 | 145 | 152 | 194 | *a* | *a* |
| $Li_{1-x}Ni_{1-x}Sc_xPO_4$ | | | | | | |
| $x = 0.25$ | 0.19 | 129 | 132 | 159 | *a* | *b* |
| $x = 0.50$ | 0.28 | 130 | 121 | 130 | *b* | *a* |
| $x = 0.75$ | 0.38 | 104 | 118 | 95 | *c* | *a* |
| $Li_{1-x}Ni_{1-x}Ti_xPO_4$ | | | | | | |
| $x = 0.25$ | 0.16 | 133 | 148 | 165 | *a* | *a* |
| $x = 0.50$[a] | 0.53 | 123 | 98 | 121 | *b* | *a* |
| $x = 0.75$ | 0.34 | 99 | 146 | 104 | *a* | *a* |
| $LiNi_{1-x}V_xPO_4$ | | | | | | |
| $x = 0.25$ | 0.10 | 138 | 144 | 182 | *a* | *a* |
| $x = 0.50$ | 0.16 | 133 | 137 | 171 | *a* | *a* |
| $x = 0.75$ | 0.08 | 130 | 136 | 161 | *a* | *a* |
| $x = 1$ ($LiVPO_4$) | 0.06 | 127 | 135 | 151 | *a* | *a* |
| $LiNi_{1-x}Cr_xPO_4$ | | | | | | |
| $x = 0.25$ | 0.22 | 140 | 138 | 177 | *b* | *b* |
| $x = 0.50$ | 0.24 | 134 | 136 | 161 | *a* | *b* |
| $LiNi_{1-x}Mn_xPO_4$ | | | | | | |
| $x = 0.25$ | 0.10 | 131 | 139 | 179 | *a* | *a* |
| $x = 0.50$ | 0.14 | 121 | 130 | 164 | *a* | *a* |
| $x = 0.75$ | 0.13 | 110 | 127 | 152 | *a* | *a* |
| $x = 1$ ($LiMnPO_4$) | 0.14 | 102 | 126 | 140 | *a* | *a* |
| $LiNi_{1-x}Fe_xPO_4$ | | | | | | |
| $x = 0.25$ | 0.09 | 134 | 150 | 182 | *a* | *a* |
| $x = 0.50$[a] | 0.11 | 134 | 154 | 171 | *a* | *a* |
| $x = 0.75$[a] | 0.18 | 114 | 140 | 161 | *a* | *a* |
| $x = 1$ ($LiFePO_4$)[b] | 0.50 | 110 | 156 | 153 | *a* | *a* |
| GGA+U [30][c] | 0.27 | 104 | 158 | 151 | *a* | – |
| $LiNi_{1-x}Co_xPO_4$ | | | | | | |
| $x = 0.25$ | 0.08 | 142 | 146 | 190 | *a* | *a* |
| $x = 0.50$[a] | 0.14 | 131 | 139 | 187 | *a* | *a* |
| $x = 0.75$ | 0.12 | 126 | 158 | 178 | *a* | *a* |
| $x = 1$ ($LiCoPO_4$) | 0.15 | 120 | 162 | 172 | *a* | *a* |
| $LiNi_{1-x}Cu_xPO_4$ | | | | | | |
| $x = 0.25$ | 0.67 | 147 | 155 | 187 | *a* | *b* |
| $LiNi_{1-x}Zn_xPO_4$ | | | | | | |
| $x = 0.25$ | 0.15 | 137 | 145 | 189 | *a* | *a* |
| $x = 0.50$ | 0.36 | 132 | 141 | 183 | *a* | *b* |
| $x = 0.75$ | 0.46 | 104 | 132 | 176 | *a* | *a* |
| $x = 1$ ($LiZnPO_4$) | 0.65 | 124 | 139 | 168 | *a* | *a* |

[a,b] Some strain calculations reached different electronic states, so the affected elastic constants and derived quantities are estimates. For b, this concerns $xz$ shear ($C_{55}$). [c] $A^{U}$ and $E_i$ computed here from the published $C_{ij}$.

## Appendix C. Magnetic configurations

Table C.1 compares three collinear antiferromagnetic orders at $x = 0.75$. We write them as spin directions on P1–P4. The host order ↑↓↑↓ and the order ↑↑↓↓ keep antiparallel alignment within each *bc* layer (P1–P4 and P2–P3), with different interlayer alignment. The ↑↓↓↑ order makes those in-layer neighbours parallel. At $x = 0.75$, the host order lies up to 26 meV per cell above the lowest tested order (Table C.1). The Co mixing energies of Section 3.2 lie within this energy scale, so we read them only as near-ideal mixing. We use the host order at $x = 0.25$, the lowest-energy tested order at $x = 0.50$ and 0.75, and the ↑↑↓↓ order for the single-metal olivines other than $LiNiPO_4$. For Mn at $x = 0.50$, the elastic and electronic calculations use a separate lithiated cell relaxed with the ↑↓↓↑ order of its Li-free cell.

***Table C.1.*** *Relative energies (meV per 28-atom cell) of the three collinear antiferromagnetic orders of $LiNi_{0.25}M_{0.75}PO_4$, written as the spin directions on P1–P4.*

| Substituent | ↑↓↑↓ (host order) | ↑↑↓↓ | ↑↓↓↑ |
|---|---|---|---|
| V | 0 | 1.5 | 37.1 |
| Cr | 0 | 1.7 | 14.7 / 26.8[a] |
| Mn | 8.4 | 0 | 45.3 |
| Fe | 10.3 | 0 | –[b] |
| Co | 1.1 | 0 | 39.8 |
| Cu | 25.9 | 0 | 5.5 |

[a] The lower value belongs to a run that relaxed into a lower-symmetry Jahn–Teller distorted structure.
[b] We obtained no high-spin $Fe^{2+}$ solution for this order.
$Zn^{2+}$ carries no moment, so at $x = 0.75$ only one magnetic order exists.

## Appendix D. Band-transport descriptors

We compute transport coefficients with BoltzTraP2 [75] (version 25.3.1) from a non-self-consistent calculation on a $6 \times 10 \times 12$ mesh Fourier-expanded onto a five times denser mesh. In the constant-relaxation-time approximation the electrical conductivity divided by the relaxation time is

$$\frac{\sigma_{\alpha\beta}(T,\mu)}{\tau} = \frac{e^2}{VN_k} \sum_{b,k} v_\alpha(b,k) v_\beta(b,k) \left[-\frac{\partial f(T,\mu)}{\partial \varepsilon}\right]_{\varepsilon=\varepsilon_{bk}} \tag{D.1}$$

where $\alpha$ and $\beta$ are Cartesian directions, $b$ is the band index, $k$ the wavevector, $v$ the band velocity, $f$ the Fermi–Dirac distribution, $\mu$ the chemical potential, $V$ the cell volume and $N_k$ the number of $k$-points. We evaluate $\sigma/\tau$ and the Seebeck coefficient in the rigid-band approximation at 300, 600 and 900 K for hole and electron densities of $10^{18}$–$10^{20}$ $cm^{-3}$. Polaron hopping governs conduction in related Fe olivines [76,77], so we use $\sigma/\tau$ to compare band-edge dispersion. Estimating absolute conductivity also requires polaron formation and migration energies [77] and their binding to Li vacancies [77,78].

We interpolate each transport trace to $10^{19}$ $cm^{-3}$ separately for each temperature and carrier type. At 300 K the Fe-substituted cells have 36–51% of the host hole $\sigma/\tau$ (Fig. D.1). The V, Cr, Mn, Fe and Zn end members give an electron $\sigma/\tau$ about 15–24 times that of $LiNiPO_4$. At fixed density, $\sigma/\tau$ decreases from 300 to 900 K for both carrier types in all the lithiated cells. The 900 K values are 25–94% of the 300 K values.

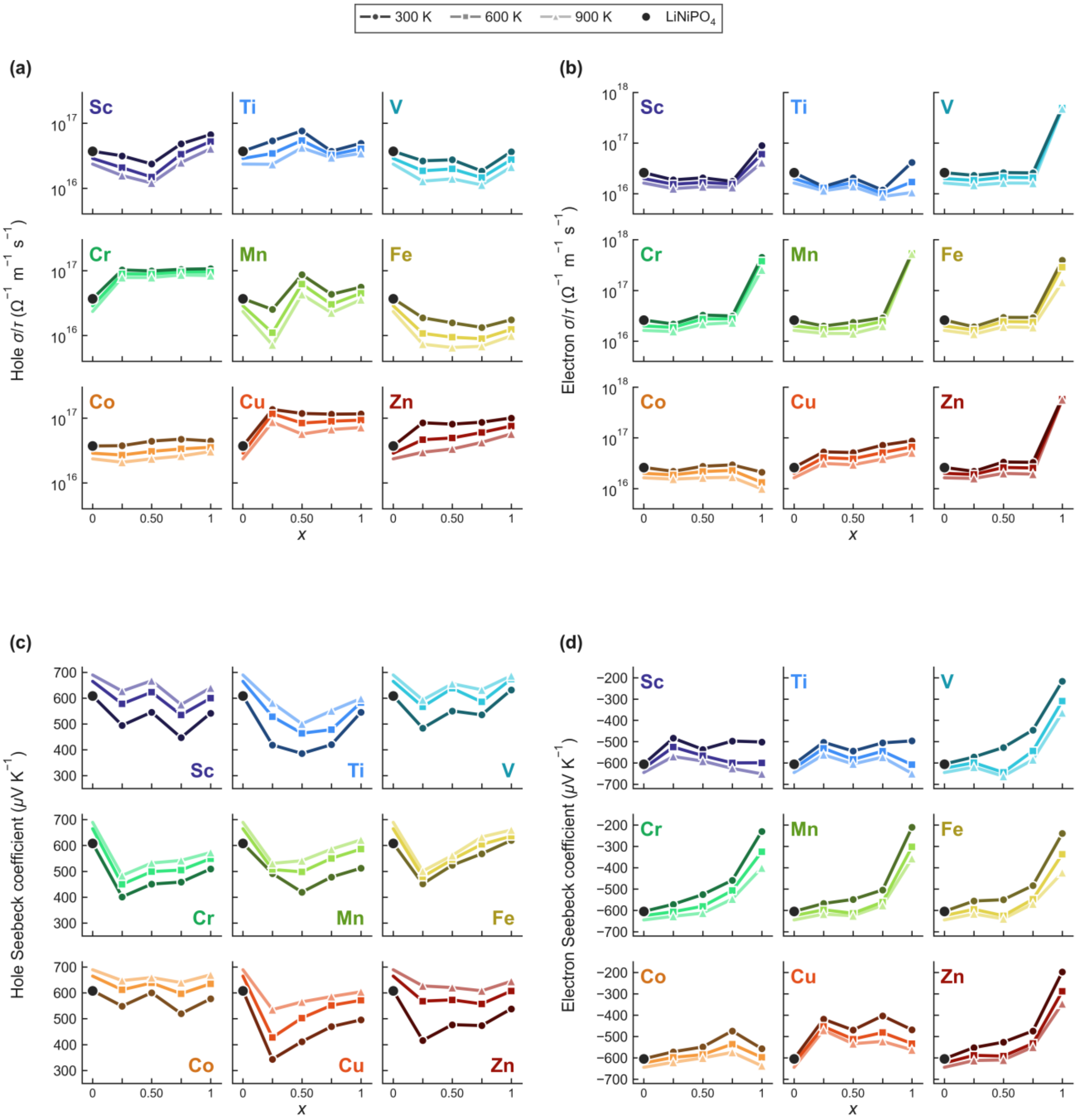

***Fig. D.1.*** *Band-transport descriptors of the lithiated cells at a carrier density of $10^{19}$ $cm^{-3}$, interpolated from the BoltzTraP2 output at fixed density for each carrier type and temperature. (a) Hole and (b) electron $\sigma/\tau$. (c) Hole and (d) electron Seebeck coefficient. Symbol shades give 300, 600 and 900 K, and $LiNiPO_4$ appears in every panel.*

## Appendix E. Projected d occupations before and after delithiation

Table E.1 gives the number of spin-resolved d-occupation eigenvalues above 0.5. All lithiated eigenvalues are at least 0.22 from the threshold. That margin narrows in some fully delithiated cells. For $CuPO_4$, two Cu eigenvalues are about 0.492 and 0.489, so the counts on those sites change if we use a threshold of 0.48.

***Table E.1.*** *Count N of spin-resolved d-occupation eigenvalues greater than 0.5, using the Hubbard projectors defined in Section 2.3. N classifies the local d-occupation pattern.*

| Composition | Site | Lithiated $N$ | Delithiated $N$ |
| --- | --- | --- | --- |
| $LiNiPO_4$ | Ni | 8 | 8 |
| Fe, $x = 0.50$ | Ni | 8 | 8 |
| Fe, $x = 0.50$ | Fe | 6 | 5 |
| V, $x = 0.50$ | Ni | 8 | 8 |
| V, $x = 0.50$ | V | 3 | 1 |
| Mn, $x = 0.50$ | Ni | 8 | 8 |
| Mn, $x = 0.50$ | Mn | 5 | 5 |
| $LiCuPO_4$ | Cu | 9 | 9 |
| $LiZnPO_4$ | Zn | 10 | 10 |

## Appendix F. Hubbard parameters and lithiated-state assignments

Table F.1 lists the Hubbard parameters. The substituent values are largest for the Jahn–Teller ions $Cr^{2+}$ (6.77 eV) and $Cu^{2+}$ (6.40 eV) and smallest for the empty and filled shells of $Sc^{3+}$ (3.59 eV) and $Zn^{2+}$ (2.75 eV). High-throughput linear response gives separate Ni parameters $U = 5.43 \pm 0.16$ eV and $J = 0.38 \pm 0.07$ eV for collinear $LiNiPO_4$, or $U - J = 5.05$ eV [79]. Its functional and projector conventions differ from those used for our effective $U$. $Fe^{2+}$ (5.02 eV) lies within the 4.81–5.14 eV range of linear-response values reported for $LiFePO_4$ with Quantum ESPRESSO and PBEsol [28] (Table F.1). Calculations with other projectors and with projector augmented-wave (PAW) datasets give smaller $Mn^{2+}$ and $Fe^{2+}$ values [4,80]. The Materials Project fits its values to experimental oxidation enthalpies of binary oxides across oxidation states [81,82], and the Ni value to the formation enthalpy of $LiNiO_2$ [82].

***Table F.1.*** *Hubbard parameters (eV) of the 3d ions in $Li_{1-\delta x}Ni_{1-x}M_xPO_4$ compared with first-principles values for the same oxidation state and with the Materials Project values.*

| Ion | $d^n$ | This work | First-principles literature, same oxidation state | | | | Materials Project [82] |
| --- | --- | --- | --- | --- | --- | --- | --- |
| | | $U_{eff}$ | $U$ | **Compound** | **Method** | **Ref.** | $U_{eff}$ |
| $Sc^{3+}$ | $d^0$ | 3.59 | 3.28 / 3.37 | $Sc_2S_3$ (two sites) | DFPT, QE PBE, ortho-atomic | [83] | – |
| $Ti^{3+}$ | $d^1$ | 5.23 | 5.48 / 3.34 | $LiTiS_2$ | scLR, VASP PAW (semicore / minimal) | [80][d] | – |
| $V^{2+}$ | $d^3$ | 4.61 | – | | | | –[b] |

| **Ion** | **d$^n$** | **This work** | **First-principles literature, same oxidation state** | | | | **Materials Project [82]** |
| --- | --- | --- | --- | --- | --- | --- | --- |
| | | **$U_{\text{eff}}$** | **$U$** | **Compound** | **Method** | **Ref.** | **$U_{\text{eff}}$** |
| $Cr^{2+}$ | $d^4$ | 6.77 | – | | | | –[b] |
| $Mn^{2+}$ | $d^5$ | 4.48 | 3.92 | $LiMnPO_4$ | LR, VASP PAW | [4] | 3.9[a] |
| | | | 4.39 / 2.19 | $LiMnPO_4$ | scLR, VASP PAW (semicore / minimal) | [80] | |
| | | | 5.28 / 3.78 / 4.44 | $LiMnPO_4$ | scLR / DFPT / scLR with +V, QE PBEsol | [28][c] | |
| $Fe^{2+}$ | $d^6$ | 5.02 | 4.3 | FeO | LR (one-shot), GGA, US-PP | [31] | 5.3[a] |
| | | | 3.71 | $LiFePO_4$ | LR, VASP PAW | [4] | |
| | | | 4.15 / 2.14 | $LiFePO_4$ | scLR, VASP PAW (semicore / minimal) | [80] | |
| | | | 4.88 / 4.81 / 5.14 | $LiFePO_4$ | scLR / DFPT / scLR with +V, QE PBEsol | [28][c] | |
| $Co^{2+}$ | $d^7$ | 4.93 | 5.05 | $LiCoPO_4$ | LR, VASP PAW | [4] | 3.32[a] |
| | | | 3.52 / 2.81 | $LiCoPO_4$ | scLR, VASP PAW (semicore / minimal) | [80] | |
| | | | 4.4 | $Co_3O_4$ (tetrahedral site) | LR, QE | [58] | |
| $Ni^{2+}$ | $d^8$ | 5.45 | 4.6 | NiO | LR (one-shot), GGA, US-PP | [31] | 6.2[a] |
| | | | 5.26 | $LiNiPO_4$ | LR, VASP PAW | [4] | |
| | | | 5.43 ± 0.16 | $LiNiPO_4$ | LR, VASP PAW ($J$ = 0.38 eV) | [79] | |
| | | | 7.43 | NiO | DFPT with +V, QE PBEsol | [33] | |
| $Cu^{2+}$ | $d^9$ | 6.40 | 9.79 | CuO (cubic) | LR (one-shot), PWscf | [84] | – |
| $Zn^{2+}$ | $d^{10}$ | 2.75 | 5.4 | ZnO | LR, QE LDA | [85] | – |

Hubbard parameters in eV. $U$ denotes $U_{\text{eff}}$ in this work. Literature values retain the definitions of the cited methods. This work, self-consistent DFPT (hp.x) with PBEsol and ortho-atomic projectors, averaged over equivalent sites. Ni from $LiNiPO_4$ (5.37–5.45 eV in the substituted cells), Sc from $LiNi_{0.75}Sc_{0.25}PO_4$, Ti from $Li_{0.75}Ni_{0.75}Ti_{0.25}PO_4$ and all other ions from $LiNi_{0.75}M_{0.25}PO_4$. LR, linear response. scLR, self-consistent LR. DFPT, density-functional perturbation theory. QE, Quantum ESPRESSO. PWscf, the plane-wave code of QE. VASP, Vienna Ab initio Simulation Package. PAW, projector augmented wave. US-PP, ultrasoft pseudopotential. GGA, generalized gradient approximation. PBE, Perdew–Burke–Ernzerhof. LDA, local density approximation. Semicore / minimal, PAW datasets with and without semicore states. +V, extended DFT+U+V. Values from different codes, projectors and pseudopotentials are not directly transferable.

[a] Materials Project effective $U$ (PBE+U, PAW) [82], fitted to experimental oxidation enthalpies of binary oxides, and for Ni to the formation enthalpy of $LiNiO_2$, by the method of Ref. [86].

[b] The Materials Project values for V (3.25 eV) and Cr (3.7 eV) are fitted to $V^{3+} \rightarrow V^{5+}$ and $Cr^{3+} \rightarrow Cr^{6+}$ [82], which do not include the 2+ state, so we make no comparison.

[c] The values 3.78 and 4.81 eV are from the Supplemental Material of Ref. [28].

[d] $LiTiS_2$ is metallic in Ref. [80].

V, Cr, Mn, Fe, Co, Cu and Zn are divalent and all Ni is $Ni^{2+}$ at every $x$, with high-spin moments of 1.7 $\mu_B$ on $Ni^{2+}$, 2.3 $\mu_B$ on $V^{2+}$, 3.2 $\mu_B$ on $Cr^{2+}$, 4.2 $\mu_B$ on $Mn^{2+}$, 3.4 $\mu_B$ on $Fe^{2+}$, 2.6 $\mu_B$ on $Co^{2+}$ and 0.7 $\mu_B$ on $Cu^{2+}$. The trivalent substituents behave as the Li-vacancy compensation of Section 2.2 assumes. In stoichiometric $LiNi_{0.75}Sc_{0.25}PO_4$ the lowest state contains $Sc^{3+}$ and a reduced $Ni^+$ ion (0.96 $\mu_B$), and for Ti a $Ti^{3+}/Ni^+$ state lies 107 meV per cell below the $Ti^{2+}$ state, so $Ti^{2+}$ is metastable. With one Li vacancy per substituent, $Sc^{3+}$ and $Ti^{3+}$ (0.7 $\mu_B$, $d^1$) coexist with $Ni^{2+}$ in every cell used here.

# Appendix G. Full property figures

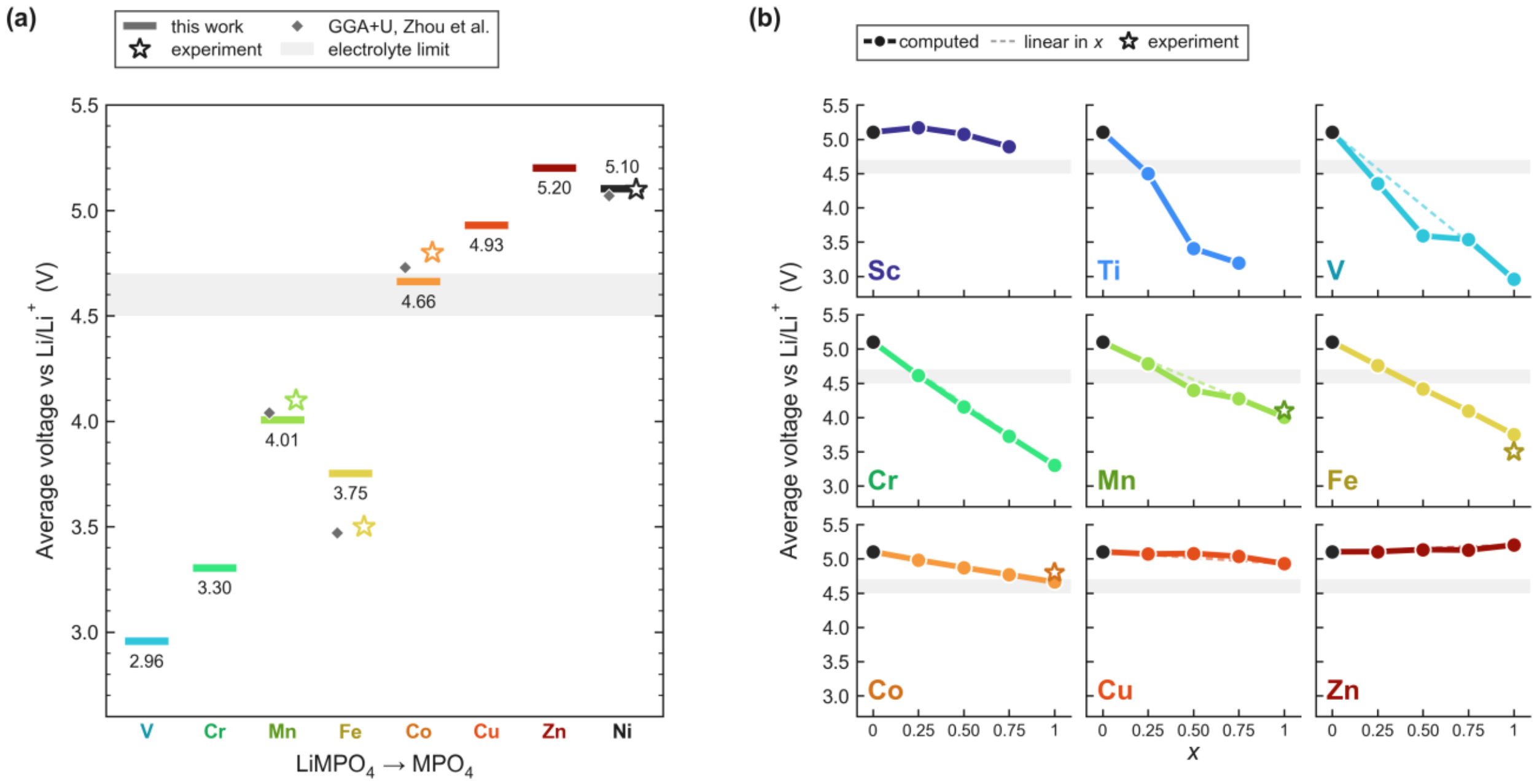

***Fig. G.1.*** *Average voltage for full delithiation. (a) End members $LiMPO_4$ compared with experiment and with the GGA+U values of Zhou et al. [4]. Stars give the experimental plateau voltages or, for Ni, the reduction peak measured by cyclic voltammetry [1,4,5,10]. (b) Average voltage against x, with the linear interpolation between $LiNiPO_4$ and $LiMPO_4$ as a guide and stars for the experimental Fe, Mn and Co end members. The grey band is the electrolyte band of Fig. 3.*

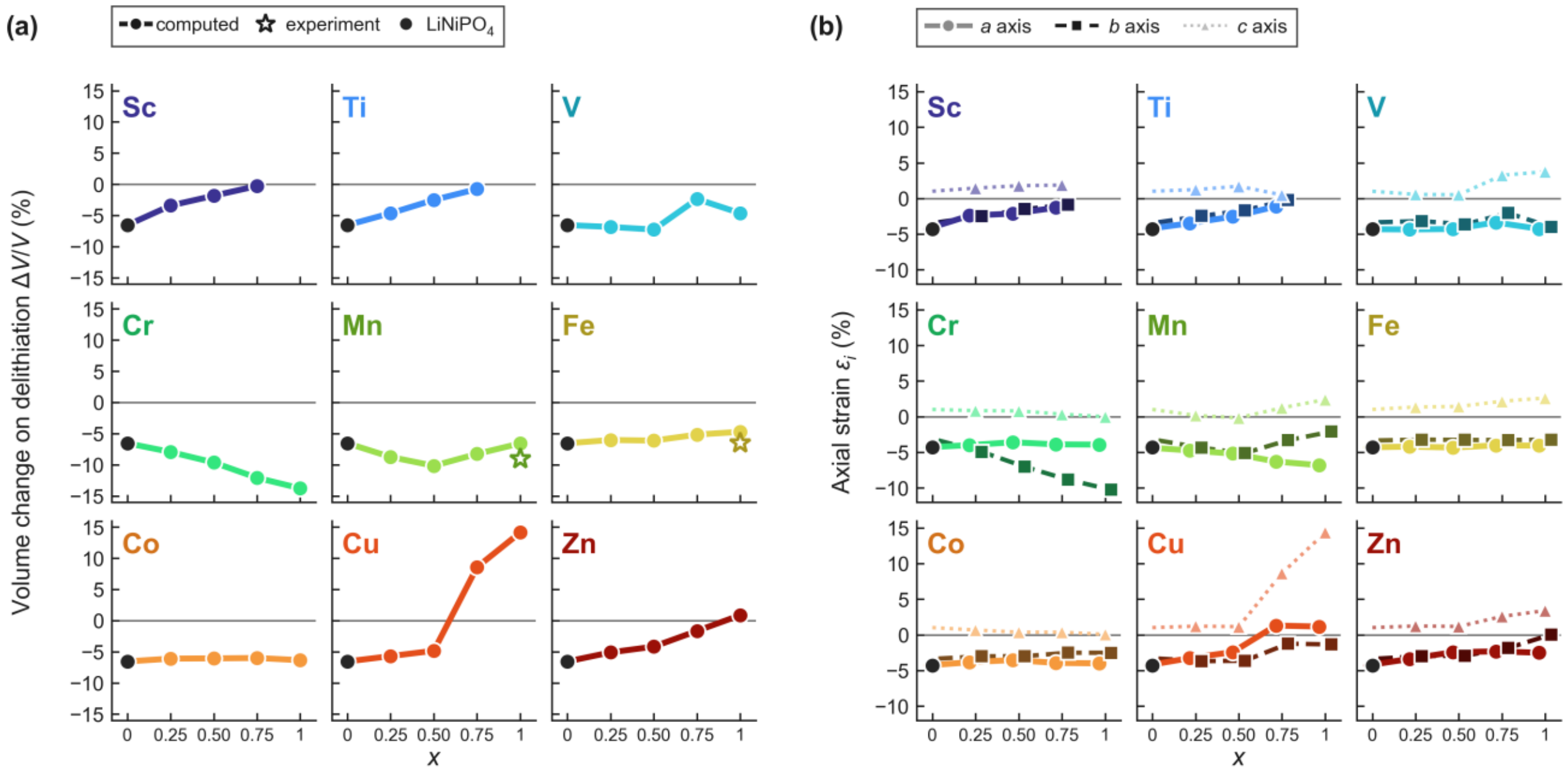

***Fig. G.2.*** *Structural change on full delithiation. (a) Volume change $\Delta V/V$, with stars for the experimental $LiFePO_4$ and $LiMnPO_4$ values compiled in Ref. [4]. (b) Axial strains along a, b and c.*

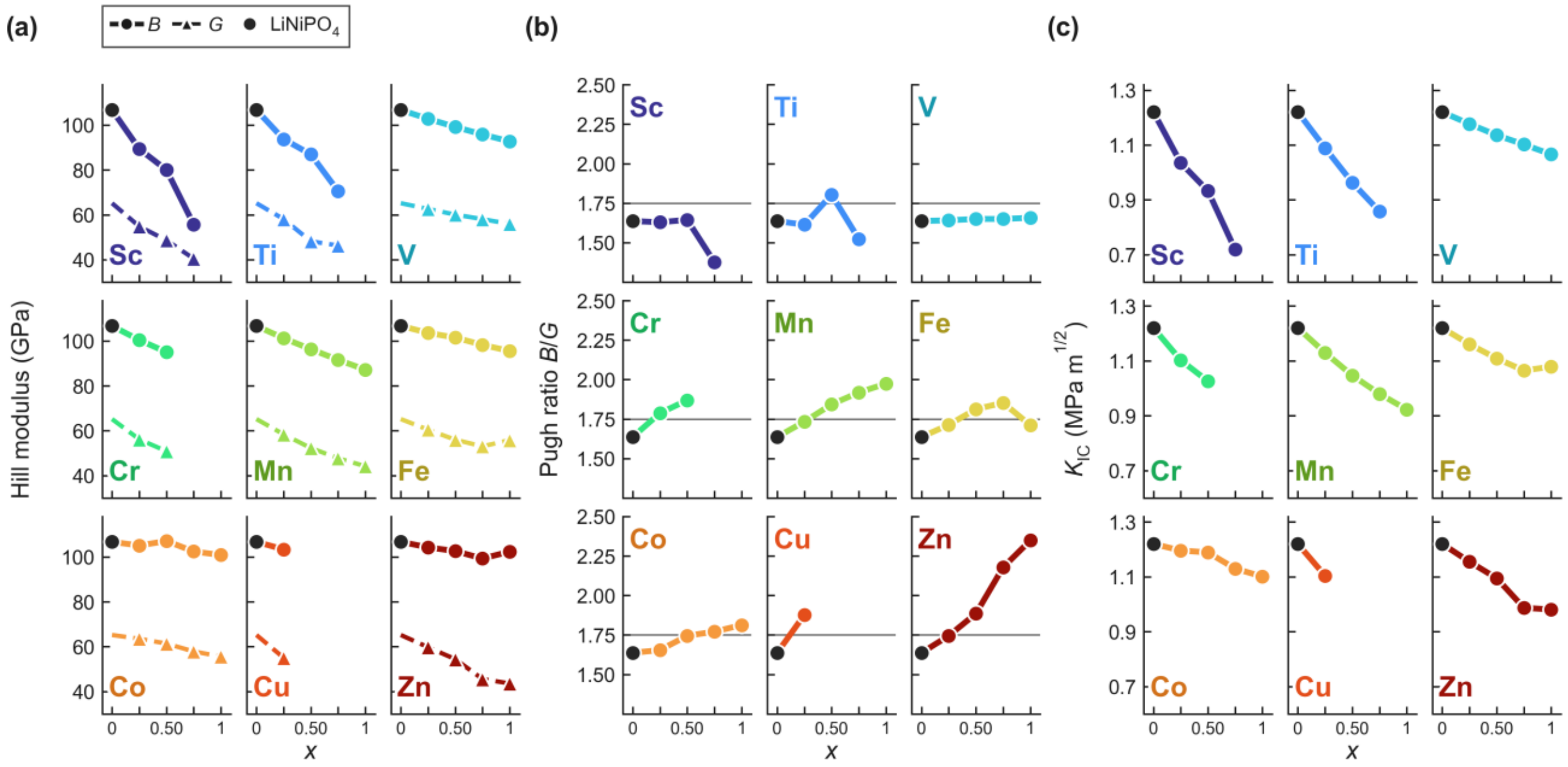

***Fig. G.3.*** *Elastic descriptors of the lithiated cells with positive-definite fitted tensors. (a) Hill bulk modulus B and shear modulus G. (b) Pugh ratio B/G, with a line at the commonly used ductile–brittle value of 1.75. (c) Fracture toughness $K_{IC}$ from the model of Niu et al. [66].*

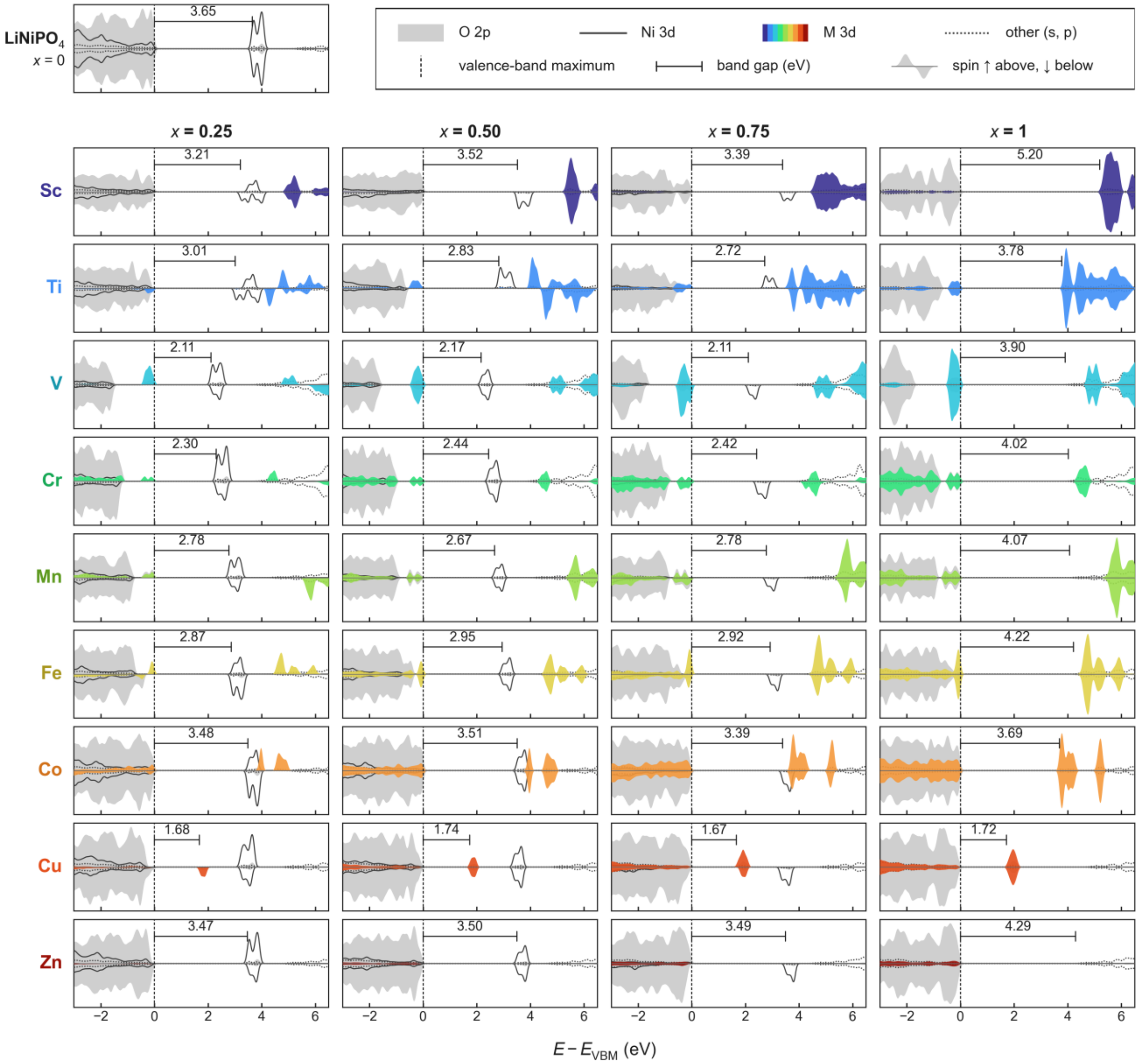

***Fig. G.4.*** *Spin-resolved projected density of states of the lithiated cells, with $LiNiPO_4$ at the top. The energy zero is the valence-band maximum (dashed line), spin up lies above the axis and spin down below, and the bracket gives the band gap in eV. Each row uses one vertical scale. The $x = 1$ Sc and Ti panels are the Li-free $ScPO_4$ and $TiPO_4$ references.*

## CRediT authorship contribution statement

Jamal Abou Haibeh: Conceptualization, Methodology, Software, Investigation, Formal analysis, Data curation, Visualization, Writing – original draft, Writing – review & editing. Félix Therrien: Methodology, Validation, Writing – review & editing. Mohamed Houache: Validation, Writing – review & editing. Yaser Abu-Lebdeh: Funding acquisition, Project administration, Writing – review & editing. Samuel Huberman: Conceptualization, Supervision, Resources, Funding acquisition, Writing – review & editing.

## Declaration of competing interest

The authors declare that they have no known competing financial interests or personal relationships that could have appeared to influence the work reported in this paper.

## Declaration of generative AI and AI-assisted technologies in the manuscript preparation process

During preparation of this manuscript, the authors used Anthropic's Claude Opus 5.5 to assist with language, figure preparation and plotting code. The authors reviewed and edited the resulting material and take responsibility for the published article.

## Data availability

The Quantum ESPRESSO input and output files of the self-consistent calculations are openly available on Zenodo [87]. The density of states, transport and elastic results can be reproduced from these inputs with the software versions and settings given in Section 2 and Appendix A.

## Acknowledgements

This work was supported by the National Research Council of Canada (NRC) through the Critical Battery Materials Initiative (CBMI). This research was enabled in part by computational resources provided by the Digital Research Alliance of Canada.